\documentclass[%
reprint,
superscriptaddress,
 amsmath,amssymb,
 aps,
prl,
longbibliography,
floatfix,
]{revtex4-2}
\usepackage{ragged2e}
\usepackage{graphicx}
\usepackage{color}
\usepackage{hyperref}
\usepackage{float}
\usepackage{array, multirow}
\usepackage{amsmath, amssymb}
\usepackage{newtxtext}              
\usepackage{booktabs}
\usepackage{xcolor} 
\usepackage{mathtools}
\usepackage{soul}
\usepackage{url}
\usepackage{qcircuit}
\usepackage[margin=0.8in]{geometry} 
\usepackage{dsfont}
\usepackage{tabularx}
\usepackage{lipsum}
\usepackage{siunitx}
\usepackage{tikz}

\usepackage{subcaption}

\hypersetup{colorlinks, 
    linkcolor={blue!75!black!80!yellow},
    citecolor={blue!75!black!80!yellow}, 
    urlcolor={blue!75!black!80!yellow}
    }

\begin{document}

\title{Characterizing quantum metrological resources and dissipation-induced enhancement in quadratic Lindbladians}

\author{Koray Aydo\u{g}an}
\affiliation{School of Physics and Astronomy, University of Minnesota, Minneapolis, Minnesota 55455 USA}
\affiliation{Center for Computational Quantum Physics, Flatiron Institute, 162 5th Avenue, New York, New York 10010 USA}
\author{Fiona J. Burnell}
\affiliation{School of Physics and Astronomy, University of Minnesota, Minneapolis, Minnesota 55455 USA}
\author{Kade Head-Marsden}
\affiliation{School of Physics and Astronomy, University of Minnesota, Minneapolis, Minnesota 55455 USA}
\affiliation{Department of Chemistry and Chemical Theory Center, University of Minnesota, Minneapolis, Minnesota 55455 USA}
\author{Anthony W. Schlimgen}
\affiliation{Department of Chemistry and Chemical Theory Center, University of Minnesota, Minneapolis, Minnesota 55455 USA}
\email{aws@umn.edu}

\begin{abstract}
Recent advances in dissipative quantum sensing have demonstrated that environmentally-driven dynamics can enhance metrological performance. Most existing approaches rely on the short-time transient dynamics of Gaussian systems, described by effective non-Hermitian Hamiltonians, which approximate the underlying dynamics for short times. Although emerging theoretical sensing protocols can offer enhanced scaling of the total quantum Fisher information (QFI), fully leveraging this enhancement can face practical challenges. Here, we introduce decompositions of the QFI that can distinguish between physical mechanisms of sensitivity enhancement in steady states of Lindbladian superconducting Gaussian systems. The decomposition allows for the study of the QFI near critical points, when boundary modes are present, and when dissipation alters the symmetry of the system. We uncover enhanced sensing protocols leveraging dissipation, where environmental interactions can activate channels due to band crossings away from the Fermi level, which are inaccessible in the Hamiltonian ground state. Our findings provide practical guidance for designing quantum sensing protocols that are robust to environmental conditions in both steady-state and transient measurements. 
\end{abstract}

\maketitle

\emph{Introduction.-- } 
Quantum sensing enables precise measurement protocols by leveraging quantum properties such as superposition and entanglement~\cite{Giovannetti:2006, Degen:2017}. Sensing performance is quantified by the quantum Fisher information (QFI), which bounds estimation precision through the Cram\'{e}r-Rao inequality, and the signal-to-noise ratio for detecting weak perturbations~\cite{Braunstein:1994, Giovannetti:2004, Paris:2009, DiCandia:2023}. For independent probes, or classical sensors, the QFI scales at most linearly with system size, defining the standard quantum limit, whereas quantum correlations can enable quadratic, or Heisenberg, scaling. Common strategies exploit maximally entangled states, such as Greenberger–Horne–Zeilinger (GHZ) states~\cite{Giovannetti:2004, Roy:2008, Frowis:2011, Kwon:2019}, or criticality near phase transitions, where long-range correlations, fidelity susceptibility, and the QFI can exhibit Heisenberg or super-Heisenberg scaling~\cite{Zanardi:2006, Montenegro:2025, Abiuso:2025, Banchi:2014, Minganti:2018, Casteels:2017, Mori:2020, Fink:2018, DiCandia:2023, Andreev:2021, Chu:2021, Sarkar:2022, Zanardi:2007, Montenegro:2021, Hotter:2024}.

Near critical points, the enhanced sensitivity of equilibrium probes is due to long-range correlations. The QFI for a state with only short-range correlations is bounded by the product of the system size and the correlation volume, which restricts its scaling to the standard quantum limit~\cite{Puig:2025, Abiuso:2025, Rams:2018, Pezze:2017, Zanardi:2007, Hauke:2016, Frerot:2018}. While criticality can enhance sensing capacity, critical states can be difficult to prepare and maintain in practical settings~\cite{Rams:2018, Chen:2021a, Gietka:2021, Montenegro:2025}. Alternatives to equilibrium sensing include dissipative platforms which exploit transient~\cite{Jafari:2017, Zhou:2018, Jing:2024, Gonzales:2022, Guan:2021, Manshouri:2025, Montenegro:2022, Zhou:2020, Jiang:2022} or steady-state sensitivity~\cite{Raghunandan:2018, Fernandez-Lorenzo:2017, Baumann:2010, Alipour:2014, Mishra:2021, Minganti:2018, Kessler:2012} under weakly-coupled system-environment interactions governed by the Lindbladian spectrum. These strategies have been realized for both bosonic~\cite{Mao:2023, Ganapathy:2023} and, increasingly, fermionic systems such as atomic clocks, Moir\'{e} materials, programmable atomic arrays, and quantum-dots~\cite{Aeppli:2024, Ma:2022, Elesin:2026, Xia:2024, He:2024, Yang:2025, Robinson:2024}. 

In this Letter, we demonstrate that short-range entangled non-equilibrium states can exhibit quantitatively large sensing capacity without relying on criticality, because the dissipation, rather than the energy, determines the occupations of the fermionic bands. In contrast to equilibrium and non-Hermitian techniques~\cite{Budich:2020, McDonald:2020, Koch:2022, Haga:2021, Abbasi:2026, Chen:2021, Chen:2022, Lau:2018, Almanakly:2026}, we study the sensitivity of the steady-states of quadratic fermionic Hamiltonians weakly coupled to an environment. We find that the steady-state QFI phase diagram exhibits sharp QFI peaks away from critical points, produced by avoided crossings in the fermion band structure \emph{away from the Fermi level}. This mechanism is notably absent in ground-state probes, whose occupations are fixed by the sign of the energy, so that the QFI is sensitive only to states near the Fermi level. Finally, while the sensitivity of the QFI in different channels has recently been explored in bosonic open systems~\cite{Melo:2026, Chatterjee:2026}, similar decompositions for fermionic open systems, which resolve the QFI by the range and symmetry of the underlying correlations, have not been presented in the existing literature. We introduce such a channel decomposition of the QFI in fermionic systems, which allows for the identification of length scales and symmetry properties of the correlations that produce a QFI response for any quadratic fermionic Lindbladian. 

\emph{Channel decomposition of QFI.-- } 
We consider quadratic $N$-fermion systems expressed in the basis of $2N$ Majorana fermions, $\hat{f}_i$, with the anti-commutation relation, $\{\hat{f}_i, \hat{f}_j\} = 2\delta_{ij}$  and $\hat{f}_i^{\dagger} = \hat{f}_i$. The correlation functions of these quadratic systems are described by the single-fermion covariance matrix, $\Gamma$, with elements,
\begin{equation}
    \Gamma_{ij}=\frac{i}{2}\textrm{Tr}([\hat{f}_i, \hat{f}_j]\rho),
    \label{eq:covariance}
\end{equation}
where $\rho$ is the system density matrix, and $[\cdot, \cdot ]$ is the commutator. The QFI, $F_Q$, can be expressed in terms of the bilinear Bures metric, $d_B$, and can be written with respect to a perturbation in the parameter $\theta$,
\begin{align}
    F_Q= \frac{1}{2}d_B(\partial
    _\theta\Gamma, \partial_\theta\Gamma) = \frac{1}{2}\sum_{i,j} \frac{(\widetilde{\partial_\theta\Gamma})^*_{ij}~(\widetilde{\partial_\theta\Gamma})_{ij}}{1-\lambda_i\lambda_j},
\end{align}
where the tilde denotes the matrix elements in the eigenbasis of $i\Gamma$~\cite{Banchi:2014, Monras:2013}. In this form, the QFI describes fluctuations in the covariance matrix due to the perturbation $\theta$.

We decompose $\partial_{\theta} \Gamma$ as the sum of two components: incoherent population shifts ($T_{\textrm{pop}}$) and coherent rotations ($T_{\textrm{rot}}$). The population of the $k^{\textrm{th}}$ free-fermion mode, $n_k$, is related to the eigenvalue of the covariance matrix, $\lambda_k$, by $\lambda_k = 1-2n_k$~\cite{Bardyn:2013}. We define the population-shift channel,
\begin{align}
    T_{\textrm{pop}} =  Vd\Lambda V^{\dagger},
\end{align}
where $V$ is the matrix of eigenvectors of $\Gamma$ and $d\Lambda$ is the diagonal matrix of diagonal elements of $\widetilde{\partial_{\theta} \Gamma}=V^\dagger \partial_\theta \Gamma V$. This channel captures the change in occupancy of the eigenmodes of $\Gamma$ in response to the perturbation. The remaining components of $\partial_{\theta} \Gamma$ can be decomposed into different rotation channels which are orthogonal to the population shifts and preserve occupation numbers; these describe changes to the eigenbasis of $\Gamma$. We consider rotations of the covariance parameterized by a small angle $\alpha$,
\begin{equation}
    \tilde{\Gamma} = e^{\alpha \Omega_{jk}} \Gamma e^{\alpha \Omega_{jk}^{\top}}  = \Gamma + \alpha[\Omega_{jk}, \Gamma] + \mathcal{O}(\alpha^2),
\end{equation}
with $(\Omega_{pq})_{jk} =  \delta_{jp}\delta_{kq} - \delta_{jq}\delta_{kp}$.
We categorize the generators and associated rotation channels into four different sets which together span $SO(2N)$~\cite{Hackl:2021},
\begin{align}
    T_{A,jj} &= [\Omega_{2j-1, 2j}, \Gamma] \quad \quad
    T_{B,jk} = [\Omega_{2j, 2k}, \Gamma] \\
    \notag
    T_{C,jk} &= [\Omega_{2j-1, 2k-1}, \Gamma] \quad
    T_{D,jk} = [\Omega_{2j-1, 2k}, \Gamma],
\end{align}
where $j\neq k$ are the site indices of complex fermions. Notably, the $A$ generators are local in the site basis, while the other generators couple two sites separated by some inter-site distance $d=\vert j-k\vert$. In terms of the Majorana basis, the $A$ and $D$ generators rotate fermions between different sub-lattices, while the $B$ and $C$ generators rotate fermions on the same sub-lattice~\cite{Altland:1997}. 

It is convenient to split the rotations into a short-range component, namely rotations through a distance $\vert j-k\vert \leq d$, and a residual long-ranged component ($T_\textrm{res}$) containing generators coupling sites with distance greater than $d$, 
\begin{align} \label{Eq:Decomp}
    T_\textrm{res} &= \partial_\theta \Gamma - T_\textrm{pop} - T_\textrm{rot}, \\ 
    T_\textrm{rot} &= \sum_{jk \atop |j-k| \leq d} \left( T_{A,jj} + T_{B,jk} + T_{C,jk} + T_{D,jk} \right).
\end{align}
Although these generators are mutually orthogonal, their response channels generally are not, so the channels are orthogonalized by L\"{o}wdin symmetric orthogonalization, with details in the Supplementary Material (SM)~\cite{suppmat,Lowdin:1950}. Letting $s = (P, j, k)$ be a composite index for generator type $P\in \{A, B, C, D\}$ and sites, $j, k$, the QFI resulting from the population channel and truncated set of rotation channels, $\tilde{F}_Q$,  is,
\begin{align}
    \tilde{F}_Q = \frac{1}{2}\bigg( d_B(T_{\textrm{pop}}, T_{\textrm{pop}})
      + \sum_{ss'} d_B(T_s, T_{s'}) \bigg).
\end{align}

The decomposition of generators in Eq.~\ref{Eq:Decomp} allows us to relate the covariance fluctuations to lattice symmetry and geometry, informing which experimental configurations and measurements will be most sensitive to the QFI response in a given system~\cite{Dvir:2023, TenHaaf:2024, Van-Loo:2026}. For example, the $A$ and $D$ generators anti-commute with the chiral sub-lattice symmetry, $\mathcal{S}_{mn}= \sum_{j} \big(\delta_{m,2j-1}\,\delta_{n,2j-1} - \delta_{m,2j}\,\delta_{n,2j}\big)$,  while the $B$ and $C$ generators commute with $\mathcal{S}$.  It follows that the $T_A$ and $T_D$ channels can contribute to the QFI only when chiral symmetry is broken, while $T_B$ and $T_C$ can contribute with or without such symmetry breaking as shown in the SM~\cite{suppmat}. 

\emph{Kitaev chain with fermion loss.--} 
We apply this decomposition to study QFI in a spinless, quadratic, one-dimensional, fermionic Hamiltonian,
\begin{equation}\label{eq:Hamiltonian}
    \hat{H} = -\mu \sum_{j} \hat{a}_j^\dagger \hat{a}_j - \sum_{j}  ( J \hat{a}_j^\dagger \hat{a}_{j+1} + \Delta \hat{a}_j \hat{a}_{j+1} + \text{h.c.}),
\end{equation}
where $\hat{a}_i$ and $\hat{a}_i^{\dagger}$ are annihilation and creation operators for complex fermions, respectively, $\mu$ is the on-site chemical potential, $J$ is the hopping strength, $\Delta = |\Delta| e^{i \phi}$ is the superconducting gap~\cite{Kitaev:2001}, and h.c. indicates the Hermitian conjugate. The Hamiltonian exhibits topologically non-trivial winding in the bulk energy spectrum with  $|\mu/J| < 2$, along with a topological phase transition (TPT) at $|\mu/J| = 2$, where the Hamiltonian gap closes and the bulk bands cross at the Fermi level~\cite{Kitaev:2001}. For dissipative dynamics, we use the Gorini-Kossakowski-Sudarshan-Lindblad (GKSL) master equation, which phenomenologically describes the dynamics of an open quantum system under the Born-Markov approximation~\cite{Gorini:1976, Lindblad:1976},
\begin{equation}\label{eq:Master}
     \dot{\rho} =  -i [\hat{H}, \rho] + \sum_k \Bigl(\hat{C}_k\rho\hat{C}_k^{\dagger} -\frac{1}{2} \{\hat{C}_k^{\dagger}\hat{C}_k, \rho \} \Bigr),
\end{equation}
where $\hat{H}$ is the system Hamiltonian and $\hat{C}_k$ is the jump operator for the $k^{\textrm{th}}$ interaction channel with the environment. We consider uniform decay rates, $\gamma_l$, with particle loss channels, $\hat{C}_k=\sqrt{\gamma_l}\hat{a}_k$. For all calculations we choose $\gamma_l/\Delta=0.02$. The GKSL formulation preserves the positivity and trace of the density matrix, thus guaranteeing at least one steady state in the long-time limit~\cite{Nigro:2019}. 

The Hamiltonian and jump operators can be written in the Majorana basis,
\begin{equation}
    \hat{H} = \frac{i}{4}\sum_{k, j=1}^{2N} \hat{f}_k h_{k j}\hat{f}_j; \quad \hat{C}_k = \sum_{j=1}^{2N} l_{k, j}\hat{f}_j,
\end{equation}
where $\hat{f}_{2k-1} = \hat{a}_k + \hat{a}^\dag_k, \ \hat{f}_{2k} = i (\hat{a}^\dag_k- \hat{a}_k )$, and $h$ and $l$ are the matrix elements of the Hamiltonian and decay rates, respectively. We can write the Lindblad equation as a Lyapunov equation, 
\begin{equation}\label{eq:Lyapunov}
    \dot{\Gamma} = -X\Gamma - \Gamma X^{\top} - Y,
\end{equation}
where $X = -h + 4\mathrm{Re}(M)$, $Y = - 8\textrm{Im}(M)$, and $M = l^{\top} l^*$. The steady-state covariance matrix is found by the solution to $\dot{\Gamma} = 0$~\cite{Prosen:2008,Bardyn:2013, Barthel:2022, Virtanen:2020}. In the eigenbasis of the Hamiltonian the elements of $\Gamma$ and $\partial_\mu\Gamma$ are,
\begin{align}\label{eq:Gamma-dGamma}
    \Gamma_{ab} = -\frac{\langle u_a|Y|u_b\rangle}{2\gamma_l + i(\epsilon_a - \epsilon_b)}; \quad
    \partial_\mu \Gamma_{ab} = -\frac{\langle u_a|[\Omega, \Gamma]|u_b\rangle}{2\gamma_l + i(\epsilon_a - \epsilon_b)},
\end{align}
where $\Omega = \sum_i \Omega_{2i-1, 2i} $, and $h|u_a\rangle=-i\epsilon_a|u_a\rangle$. Using this form, we can find level-weighted sensitivity of the fermionic bands with $
w_a = \sum_{b,\,\epsilon_b>0} |(\partial_\mu \Gamma)_{ab}|^2$. Further details of the derivation are provided in the SM~\cite{suppmat}. 

\emph{Symmetries and exact versus avoided crossings.--}
For the Kitaev chain with loss channels, the purity gap closes at $\mu=\pm 2J$, on the same lines as the TPT of the Hamiltonian~\cite{Altland:2021}. Crucially, the local jump operators violate the chiral symmetry in the time-evolved state~\cite{Altland:2021, Mcginley:2020}. In the dissipative case, the lines also lack a known non-trivial topological invariant~\cite{Deng:2026}; we refer to these features as dissipative-critical lines (DCLs).

\begin{figure}
    \centering
    \includegraphics[width=\linewidth]{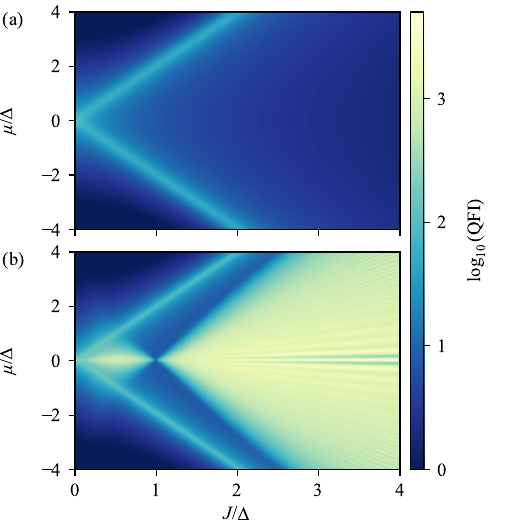}
    \caption{QFI phase diagrams of steady states of 50-site Kitaev chains with (a) periodic and (b) open boundary conditions.}
    \label{fig:obc-pbc}
\end{figure}

In Figure~\ref{fig:obc-pbc}, we show the dissipative QFI phase diagrams in terms of $\mu$ and $J$, in units of $\Delta$ with both (a) periodic boundary conditions (PBC) and (b) open boundary conditions (OBC). Both PBC and OBC have large QFI along the DCLs, $\mu=\pm2J$, while the OBC system exhibits structured fan lines within the Hamiltonian topological phase. In the Hamiltonian ground state the fermion parity switches within the topological phase~\cite{DasSarma:2012}, whereas the steady state is a mixture of even and odd fermion parity states, with the dominant parity changing along the Hamiltonian parity-switching lines~\cite{Lieu:2020}. Interestingly, the fan lines in the steady-state QFI are not related to this parity-switching effect, and indeed their maxima do not occur at the points. 

\begin{figure}
    \centering
    \includegraphics[width=\linewidth]{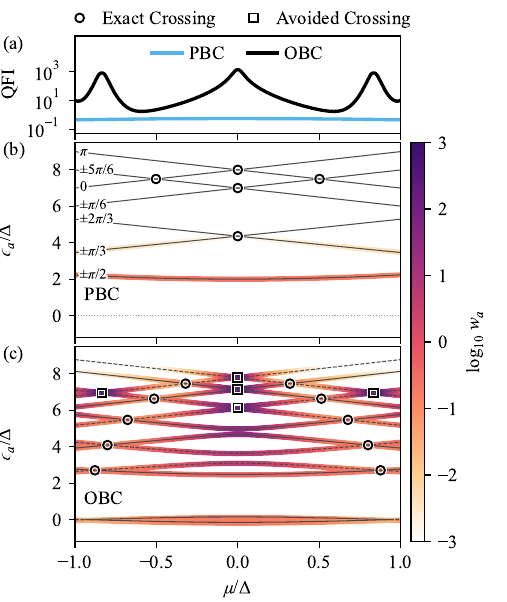}
    \caption{QFI and level crossings along $J/\Delta=4$ for an 12-site chain with uniform loss. (a) QFI under OBC (black) and PBC (blue). The single-particle energies $\epsilon_a$, with eigenvectors $u_a$, under (b) PBC and (c) OBC, colored by $w_a$ over the positive-energy levels $b$. Solid and dashed lines in (c) denote different reflection symmetry sectors. Circles and squares denote exact and avoided crossings, respectively.}
    \label{fig:crossings}
\end{figure}

The contrast between the PBC and OBC QFI phase diagrams in Fig.~\ref{fig:obc-pbc} is notable because in many contexts the relevant differences between these two is the OBC fermion parity switching of the ground state. In the presence of dissipation, however, the fan lines observed with OBC can be attributed to broken translation symmetry ($\mathcal{T}$), and that the energy eigenstates have a predominantly particle- or hole-like character, such that the fermion loss preferentially occupies states for which $\partial \epsilon / \partial \mu$ is positive, as shown in the SM~\cite{suppmat}. With PBC and uniform loss, translation symmetry prevents level crossings between these occupied and unoccupied states from contributing to the QFI. For each momentum, $k$, the spectrum contains one pair of positive and negative energy modes separated by a finite gap, so degeneracies can only occur between modes of different momenta. Translationally invariant shifts in $\mu$ cannot couple these modes; thus $(\partial_\mu h)_{ab}=\langle u_a|\partial_\mu h|u_b\rangle =0$. For uniform dissipation, the dissipator also cannot couple different momentum sectors. Thus, level crossings in the Hamiltonian spectrum do not enhance the QFI as shown in Figs.~\ref{fig:crossings}(a) and (b). 

We can break translational invariance in two ways: (i) removing the bond between the first and last sites from the Hamiltonian, resulting in OBC with reflection symmetry ($\mathcal{R}$), and (ii) introducing a defect through dissipation, where we double the loss rate on a single site. Opening the chain removes the conservation of momentum, leaving only reflection symmetry. This lifts the double degeneracy of each energy level, leading to $N$ positive energy states as shown in Fig.~\ref{fig:crossings}(c). The bulk eigenfunctions are standing waves with even (odd) reflection parity when the system size is a half-integer (integer) number of wavelengths. As shown in Fig.~\ref{fig:crossings}, the levels now interact in two ways: exact crossings, which occur between eigenstates in different reflection sectors, and avoided crossings, between eigenstates in the same reflection sector.  

The multiple crossings observed at $\mu=0$ are a result of an additional sub-lattice symmetry~\cite{Wakatsuki:2014}, with the Majorana operators separating into two decoupled chains, each with alternating bonds $J\pm\Delta$~\cite{Leumer:2020}. For even $N$, the two decoupled chains differ only at their ends, so that their levels form nearly degenerate pairs, whose gap decreases with $N$. Since $\delta\mu$ couples the two chains, every pair forms an avoided crossing at $\mu=0$. These crossings occur between pairs of levels with opposite particle-hole polarization for $\mu \neq 0$~\cite{Danon:2020}, as shown in the SM~\cite{suppmat}. Thus with fermion loss, only one of the members of each crossing pair is occupied in the steady state.  Near the avoided crossing, however, the two bands strongly hybridize and neither exhibits strong particle-hole polarization.  Over an interval of $\mu$ set by the gap and the loss rate, the Hamiltonian evolution and fermion loss channel compete. There, the steady state develops inter-mode coherence as the particle-hole polarization of the steady state eigenvectors rapidly changes, as shown in the band structure occupations in the SM~\cite{suppmat}. As all pairs undergo this exchange at $\mu=0$, their combined response enhances $\partial_\mu \Gamma$ and produces the central QFI peak in Fig.~\ref{fig:crossings}(a). For odd $N$, the two chains are mirror images with identical spectra~\cite{Leumer:2020}, so the crossings at $\mu=0$ remain exact, and the central peak disappears. Further avoided crossings away from $\mu=0$ produce side peaks whose positions depend on the system size, and result in the fan lines seen in Fig.~\ref{fig:obc-pbc}(b). Crossings outside the topological phase join levels that have similar particle-hole polarization, consistent with the low QFI in Fig.~\ref{fig:obc-pbc} as detailed in the SM~\cite{suppmat}.

\begin{figure}
    \centering
    \includegraphics[width=\linewidth]{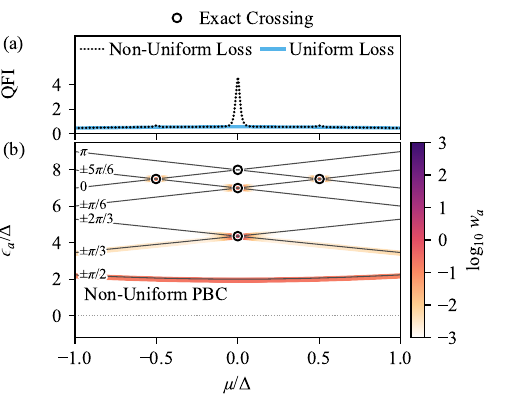}
    \caption{QFI and level crossings along $J/\Delta=4$ for $N=12$ under PBC with non-uniform loss, $2\gamma_l$ on one site only. Circles denote exact crossings between levels of different momentum sectors.}
    \label{fig:crossings-defect}
\end{figure}

On the other hand, breaking the translational invariance only with a defect in the dissipator leaves the energy levels and the exact crossings of the Hamiltonian unchanged as shown in Fig.~\ref{fig:crossings-defect}. The level crossings at $\mu=0$ are again a result of the system separating into two decoupled Majorana chains. With PBC these are identical, and for even $N$ this leads to an exact degeneracy between the levels at $k$ and $k+\pi$. When translation invariance is broken by the dissipator, the particle loss can mix these modes, despite their different momenta. Near level crossings that occur as $\mu$ is varied, broken translation invariance results in additional mixing of the two crossing bands as shown in the SM~\cite{suppmat}, so that $\partial \Gamma$ is enhanced. This produces the central peak at $\mu=0$ where several crossings coincide and the two weak side peaks which depend on the system size. In contrast to OBC, the two levels are not hybridized directly, but weakly coupled only through the pair correlations redistributed by the defect, so that the central peak is two orders of magnitude smaller than OBC. 

While the mechanism that enhances QFI at avoided crossings stems from the fact that decoherence prefers to fill hole-like bands in the steady state, this enhancement is stable to adding a finite gain rate, as shown in the SM~\cite{suppmat}. The QFI response decreases with increasing gain rates, and vanishes only when gain and loss are equal.

\emph{Channel decomposition on the steady state.--} 
To understand the role of chiral symmetry breaking in the QFI response, we decompose the QFI into the $T_A,T_B,T_C,$ and $T_D$ channels with increasing distance cutoff $d$, along with the residual rotation elements. The $T_A$ and $T_D$ channels respond only through cross terms between the chirally symmetric component of $\Gamma$ and the symmetry-breaking component induced by the loss, whereas the $T_B$ and $T_C$ response has contributions from both the symmetric and symmetry-breaking components, as shown in the SM~\cite{suppmat}. The $T_A$ and $T_D$ channels thus indicate how much the chiral symmetry breaking contributes to the QFI.

\begin{figure}[h!]
    \centering
    \includegraphics[width=\linewidth]{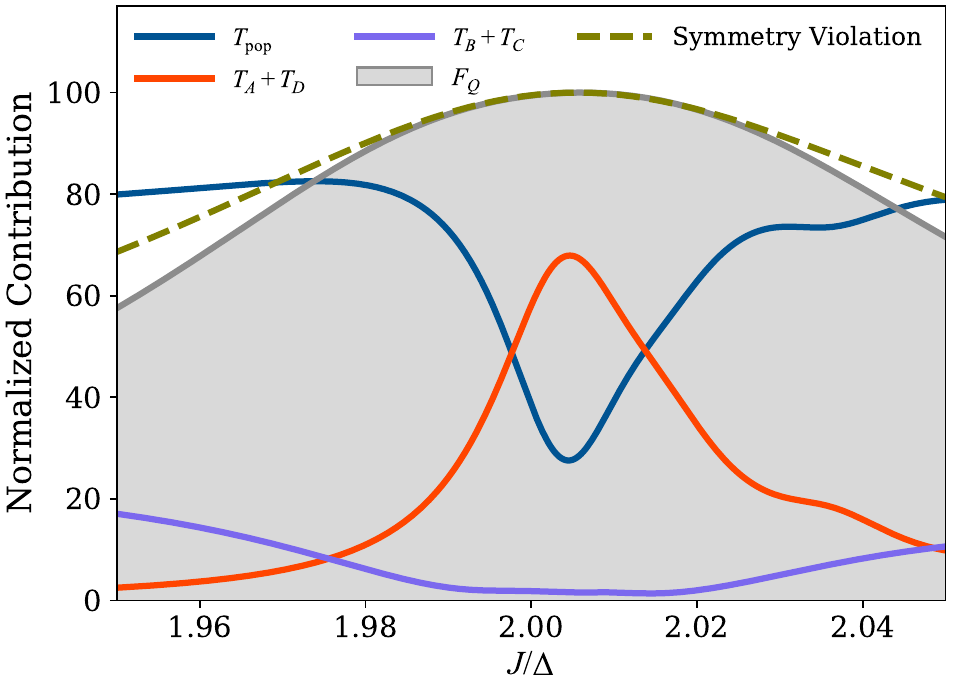}
    \caption{QFI decomposed into the channels $T_{\mathrm{pop}}$ (blue), $T_A+T_D$ (orange), and $T_B+T_C$ (purple) for $N=100$ with PBC and $\mu/\Delta=4$, at $J/\Delta \approx 2$. The shaded area shows the total QFI, $F_Q$, and the dashed line shows the deviation from chiral symmetry $||\{\mathcal{S},\Gamma\}||$, each normalized to their maxima.}
    \label{fig:residual-decomp-dcl}
\end{figure}

The resulting decomposition for a 100-site chain with PBC along $\mu/\Delta=4$, which crosses the DCL at $J/\Delta=2$, is shown in Fig.~\ref{fig:residual-decomp-dcl}. The dashed line shows the deviation of the steady state from chiral symmetry, and the solid lines show the channel contributions. The distance dependence of the channels and the contributions from cross terms $P \neq Q$ are shown in the SM~\cite{suppmat}. Near the critical region $J/\Delta\approx2$, recovering all of the QFI requires generators that span the entire chain-length, as described in detail in the SM~\cite{suppmat}.

\begin{figure}[h!]
    \centering
    \includegraphics[width=\linewidth]{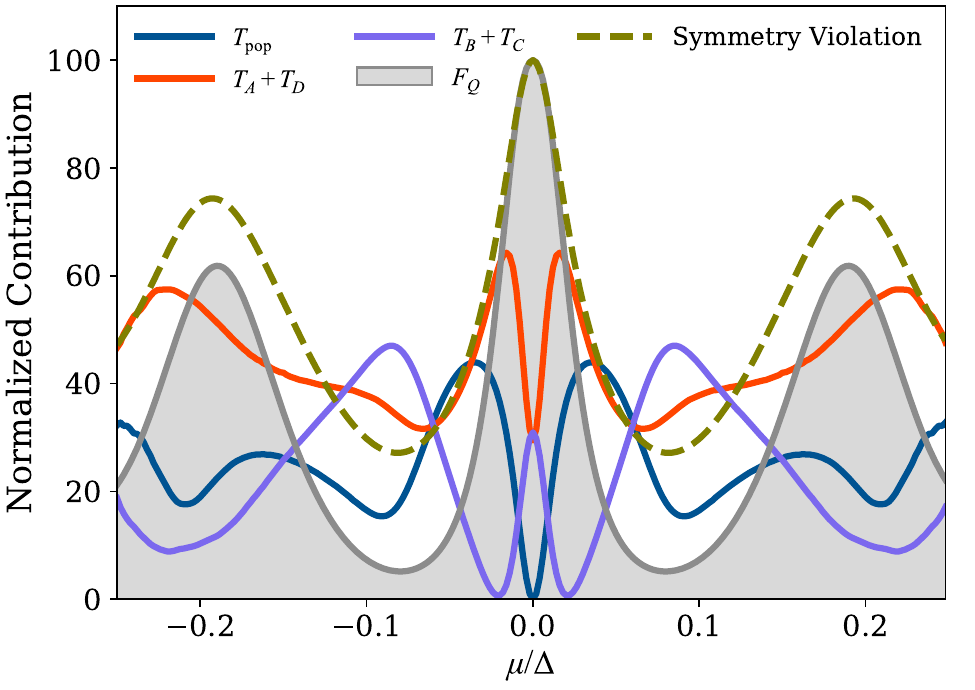}
    \caption{QFI decomposed into the channels $T_{\mathrm{pop}}$ (blue), $T_A+T_D$ (orange), and $T_B+T_C$ (purple) for $N=100$ with OBC and $\mu/\Delta\approx0$, at $J/\Delta = 4$. The shaded area shows the total QFI, $F_Q$, and the dashed line shows the deviation from chiral symmetry $||\{\mathcal{S},\Gamma\}||$, each normalized to their maxima.}
    \label{fig:decomp-fan}
\end{figure}

Figure~\ref{fig:decomp-fan} shows how the dominant contribution to the QFI changes at $J/\Delta=4$ across several fan lines for $N=100$.  Near a fan line, the response is dominated by the chiral-symmetry-breaking $T_A$ and $T_D$ channels, while away from the fan line the $T_B$ and $T_C$ channels have a larger contribution. Thus the decomposition separates the symmetry-preserving rotations at the centers of the fan lines from the predominantly symmetry-breaking response near the DCL.

Because the fan lines lie within the gapped phase, the fermion correlations are short-ranged. Consequently, for $N=100$, a cutoff of $d = 10$ is sufficient to capture nearly all of the QFI as shown in the SM~\cite{suppmat}. A further feature of the OBC phase diagram is the discontinuity at $\mu = 0$ and $J/\Delta=1$, which is known as the sweet spot~\cite{Dourado:2025, Dourado:2026}. This coincides with the smallest value of $|| \{ S, \Gamma \}||$ in the dissipative phase diagram, and hence the smallest violation of chiral symmetry. Although the sweet spot offers well-known advantages in topological qubit implementations~\cite{Dvir:2023, Bordin:2023, Sarma:2015, Dourado:2026, Dourado:2025}, its QFI is minimal, with contributions from the $T_A$ and $T_D$ channels nearly vanishing due to the preserved chiral symmetry. This suggests that the large QFI response at the avoided crossings also requires breaking of chiral symmetry as discussed in the SM~\cite{suppmat}. 

Finally, we compare the scaling of the QFI with the system size. Near the DCL, dissipation changes the quadratic scaling of a critical Hamiltonian ground state~\cite{Sarkar:2022, DiFresco:2026} to linear scaling in the dissipative steady state, similar to a classical phase transition. Despite the asymptotic advantage of the ground state, the non-equilibrium QFI is larger than its equilibrium counterpart up to about 450 sites, as shown in the SM~\cite{suppmat}. The QFI separates into a bulk contribution, growing linearly with $N$, and a contribution due to the open boundaries, which becomes independent of $N$ for long chains. At the DCL, the bulk contribution dominates, whereas at the fan lines the enhancement is mostly due to the boundary modes, which we show in more detail in the SM~\cite{suppmat}. The fan lines are therefore most advantageous for chains of moderate length. At $\mu=0$ the dissipative chain QFI exceeds that of the ground state TPT by two orders of magnitude for $N=100$, and remains quantitatively larger up to about $N=900$ sites, as shown in the SM~\cite{suppmat}.

\emph{Outlook.-- }
Here, we describe an unconventional route to quantum sensing in fermionic systems in which short-range-entangled steady states of dissipative systems become highly sensitive probes away from critical points. Unlike established mechanisms, which rely heavily on criticality or long-range entanglement, this enhancement originates from the dissipation itself. In the ground state, the occupations of the fermionic bands are pinned by the Fermi level, so that a strong response requires the gap to close, which can be restrictive in practice. Dissipation lifts this requirement, as it determines the occupations independently of the energies. Furthermore, we develop a QFI decomposition that applies to both bosonic and fermionic quadratic Lindbladians and identifies the symmetry channels and spatial ranges behind the response. This decomposition can guide the optimization of sensing protocols for maximizing parameter estimation precision~\cite{Aydogan:2025, Chu:2026, Bai:2021}.

These ingredients may be compatible with current realizations of Kitaev chains~\cite{Dvir:2023, Zhang:2026, Van-Loo:2026}, where sensitivity to gate voltage noise and charge impurities motivates our choice of using the chemical potential as the estimated parameter~\cite{Gergs:2016}. Notably, dissipation plays a dual role: it generates the enhanced sensitivity in a steady state that is robust to the dissipation by construction. The decomposition method can be further applied to topological systems in other symmetry classes~\cite{Altland:1997}. Given the link between QFI scaling and winding numbers~\cite{Zhang:2018}, future work can include resolving contributions reflecting topological invariants. Our analysis of band structure combined with decompositions of interactions into spatial- and symmetry-specific components provides new avenues to exploit the high-energy state interactions in dissipative fermionic systems for precise quantum sensing.

\emph{Acknowledgments.-- } 
KHM acknowledges start-up funding from the University of Minnesota. FJB is grateful for support from the Tang Research fund at the University of Minnesota.  KA gratefully acknowledges the support of the Flatiron Institute during the Pre-Doctoral Researcher Program. The Flatiron Institute is a division of the Simons Foundation. All authors acknowledge the computational resources provided by the Minnesota Supercomputing Institute (MSI) at the University of Minnesota.

\bibliography{main} 

@article{Ganapathy:2023,
  title = {Broadband Quantum Enhancement of the {LIGO} Detectors with Frequency-Dependent Squeezing},
  author = {Ganapathy, D. and Jia, W. and Nakano, M. and Xu, V. and Aritomi, N. and Cullen, T. and Kijbunchoo, N. and Dwyer, S. E. and Mullavey, A. and McCuller, L. and others},
  collaboration = {LIGO O4 Detector Collaboration},
  journal = {Phys. Rev. X},
  volume = {13},
  number = {4},
  pages = {041021},
  year = {2023},
  doi = {10.1103/PhysRevX.13.041021}
}

@article{Aeppli:2024,
  title = {Clock with $8\ifmmode\times\else\texttimes\fi{}{10}^{\ensuremath{-}19}$ Systematic Uncertainty},
  author = {Aeppli, Alexander and Kim, Kyungtae and Warfield, William and Safronova, Marianna S. and Ye, Jun},
  journal = {Phys. Rev. Lett.},
  volume = {133},
  issue = {2},
  pages = {023401},
  numpages = {7},
  year = {2024},
  month = {Jul},
  publisher = {American Physical Society},
  doi = {10.1103/PhysRevLett.133.023401},
  url = {https://link.aps.org/doi/10.1103/PhysRevLett.133.023401}
}

@article{Yang:2025,
  title = {Clock Precision beyond the Standard Quantum Limit at ${10}^{\ensuremath{-}18}$ Level},
  author = {Yang, Y. A. and Miklos, Maya and Tso, Yee Ming and Kraus, Stella and Hur, Joonseok and Ye, Jun},
  journal = {Phys. Rev. Lett.},
  volume = {135},
  issue = {19},
  pages = {193202},
  numpages = {7},
  year = {2025},
  month = {Nov},
  publisher = {American Physical Society},
  doi = {10.1103/6v93-whwq},
  url = {https://link.aps.org/doi/10.1103/6v93-whwq}
}

@article{Ma:2022,
	title = {Intelligent infrared sensing enabled by tunable moiré quantum geometry},
	volume = {604},
	copyright = {2022 The Author(s), under exclusive licence to Springer Nature Limited},
	issn = {1476-4687},
	url = {https://www.nature.com/articles/s41586-022-04548-w},
	doi = {10.1038/s41586-022-04548-w},
	number = {7905},
	urldate = {2026-11-06},
	journal = {Nature},
	publisher = {Nature Publishing Group},
	author = {Ma, Chao and Yuan, Shaofan and Cheung, Patrick and Watanabe, Kenji and Taniguchi, Takashi and Zhang, Fan and Xia, Fengnian},
	month = apr,
	year = {2022},
	pages = {266--272},
}

@article{Elesin:2026,
	title = {Correlated insulator {Moiré} bolometer},
	volume = {17},
	copyright = {2026 The Author(s)},
	issn = {2041-1723},
	url = {https://www.nature.com/articles/s41467-026-76389-4},
	doi = {10.1038/s41467-026-76389-4},
	number = {1},
	urldate = {2026-11-06},
	journal = {Nature Communications},
	publisher = {Nature Publishing Group},
	author = {Elesin, L. and Shilov, A. L. and Kravtsov, M. and Zhou, X. and Lukianov, M. and Kuksov, A. and Jana, S. and Iorsh, I. and Izmaylov, R. and Shein, K. and Gayduchenko, I. and Taniguchi, T. and Watanabe, K. and Novoselov, K. S. and Goltsman, G. N. and Principi, A. and Bandurin, D. A.},
	month = aug,
	year = {2026},
	pages = {9573},
}

@article{Xia:2024,
	title = {Optical readout of the chemical potential of two-dimensional electrons},
	volume = {18},
	copyright = {2024 The Author(s), under exclusive licence to Springer Nature Limited},
	issn = {1749-4893},
	url = {https://www.nature.com/articles/s41566-024-01377-3},
	doi = {10.1038/s41566-024-01377-3},
	number = {4},
	urldate = {2026-11-06},
	journal = {Nature Photonics},
	publisher = {Nature Publishing Group},
	author = {Xia, Zhengchao and Zeng, Yihang and Shen, Bowen and Dery, Roei and Watanabe, Kenji and Taniguchi, Takashi and Shan, Jie and Mak, Kin Fai},
	month = apr,
	year = {2024},
	pages = {344--349},
}

@article{He:2024,
	title = {Dynamically tunable moiré exciton {Rydberg} states in a monolayer semiconductor on twisted bilayer graphene},
	volume = {23},
	copyright = {2024 The Author(s), under exclusive licence to Springer Nature Limited},
	issn = {1476-4660},
	url = {https://www.nature.com/articles/s41563-023-01713-y},
	doi = {10.1038/s41563-023-01713-y},
	number = {2},
	urldate = {2026-11-06},
	journal = {Nature Materials},
	publisher = {Nature Publishing Group},
	author = {He, Minhao and Cai, Jiaqi and Zheng, Huiyuan and Seewald, Eric and Taniguchi, Takashi and Watanabe, Kenji and Yan, Jiaqiang and Yankowitz, Matthew and Pasupathy, Abhay and Yao, Wang and Xu, Xiaodong},
	month = feb,
	year = {2024},
	pages = {224--229},
}

@article{Robinson:2024,
	title = {Direct comparison of two spin-squeezed optical clock ensembles at the {$10^{-17}$} level},
	volume = {20},
	copyright = {2024 The Author(s), under exclusive licence to Springer Nature Limited},
	issn = {1745-2481},
	url = {https://www.nature.com/articles/s41567-023-02310-1},
	doi = {10.1038/s41567-023-02310-1},
	number = {2},
	urldate = {2026-11-08},
	journal = {Nature Physics},
	publisher = {Nature Publishing Group},
	author = {Robinson, John M. and Miklos, Maya and Tso, Yee Ming and Kennedy, Colin J. and Bothwell, Tobias and Kedar, Dhruv and Thompson, James K. and Ye, Jun},
	month = feb,
	year = {2024},
	pages = {208--213},
}

@article{Rams:2018,
  title = {At the Limits of Criticality-Based Quantum Metrology: Apparent Super-Heisenberg Scaling Revisited},
  author = {Rams, Marek M. and Sierant, Piotr and Dutta, Omyoti and Horodecki, Pawe{\l{}} and Zakrzewski, Jakub},
  journal = {Phys. Rev. X},
  volume = {8},
  issue = {2},
  pages = {021022},
  numpages = {16},
  year = {2018},
  month = {Apr},
  publisher = {American Physical Society},
  doi = {10.1103/PhysRevX.8.021022},
  url = {https://link.aps.org/doi/10.1103/PhysRevX.8.021022}
}

@article{Chen:2021a,
  title = {Effects of local decoherence on quantum critical metrology},
  author = {Chen, Chong and Wang, Ping and Liu, Ren-Bao},
  journal = {Phys. Rev. A},
  volume = {104},
  issue = {2},
  pages = {L020601},
  numpages = {5},
  year = {2021},
  month = {Aug},
  publisher = {American Physical Society},
  doi = {10.1103/PhysRevA.104.L020601},
  url = {https://link.aps.org/doi/10.1103/PhysRevA.104.L020601}
}

@article{Hauke:2016,
	title = {Measuring multipartite entanglement through dynamic susceptibilities},
	volume = {12},
	copyright = {2016 Springer Nature Limited},
	issn = {1745-2481},
	url = {https://www.nature.com/articles/nphys3700},
	doi = {10.1038/nphys3700},
	number = {8},
	urldate = {2026-12-12},
	journal = {Nature Physics},
	publisher = {Nature Publishing Group},
	author = {Hauke, Philipp and Heyl, Markus and Tagliacozzo, Luca and Zoller, Peter},
	month = aug,
	year = {2016},
	pages = {778--782},
}

@article{Frerot:2018,
  title = {Quantum Critical Metrology},
  author = {Fr{\'e}rot, Ir{\'e}n{\'e}e and Roscilde, Tommaso},
  journal = {Phys. Rev. Lett.},
  volume = {121},
  issue = {2},
  pages = {020402},
  numpages = {6},
  year = {2018},
  month = {Jul},
  publisher = {American Physical Society},
  doi = {10.1103/PhysRevLett.121.020402},
  url = {https://link.aps.org/doi/10.1103/PhysRevLett.121.020402}
}

@article{Lau:2018,
	title = {Fundamental limits and non-reciprocal approaches in non-{Hermitian} quantum sensing},
	volume = {9},
	copyright = {2018 The Author(s)},
	issn = {2041-1723},
	url = {https://www.nature.com/articles/s41467-018-06477-7},
	doi = {10.1038/s41467-018-06477-7},
	number = {1},
	urldate = {2026-12-15},
	journal = {Nature Communications},
	publisher = {Nature Publishing Group},
	author = {Lau, Hoi-Kwan and Clerk, Aashish A.},
	month = oct,
	year = {2018},
	pages = {4320},
}

@article{Gietka:2021,
  doi = {10.22331/q-2021-07-01-489},
  url = {https://doi.org/10.22331/q-2021-07-01-489},
  title = {Adiabatic critical quantum metrology cannot reach the {H}eisenberg limit even when shortcuts to adiabaticity are applied},
  author = {Gietka, Karol and Metz, Friederike and Keller, Tim and Li, Jing},
  journal = {{Quantum}},
  issn = {2521-327X},
  publisher = {{Verein zur F{\"{o}}rderung des Open Access Publizierens in den Quantenwissenschaften}},
  volume = {5},
  pages = {489},
  month = jul,
  year = {2021}
}

@article{Mao:2023,
	title = {Quantum-enhanced sensing by echoing spin-nematic squeezing in atomic {Bose}–{Einstein} condensate},
	volume = {19},
	copyright = {2023 The Author(s), under exclusive licence to Springer Nature Limited},
	issn = {1745-2481},
	url = {https://www.nature.com/articles/s41567-023-02168-3},
	doi = {10.1038/s41567-023-02168-3},
	number = {11},
	urldate = {2026-11-06},
	journal = {Nature Physics},
	publisher = {Nature Publishing Group},
	author = {Mao, Tian-Wei and Liu, Qi and Li, Xin-Wei and Cao, Jia-Hao and Chen, Feng and Xu, Wen-Xin and Tey, Meng Khoon and Huang, Yi-Xiao and You, Li},
	month = nov,
	year = {2023},
	pages = {1585--1590},
}

@article{Kessler:2012,
  title = {Dissipative phase transition in a central spin system},
  author = {Kessler, E. M. and Giedke, G. and Imamoglu, A. and Yelin, S. F. and Lukin, M. D. and Cirac, J. I.},
  journal = {Phys. Rev. A},
  volume = {86},
  issue = {1},
  pages = {012116},
  numpages = {21},
  year = {2012},
  month = {Jul},
  publisher = {American Physical Society},
  doi = {10.1103/PhysRevA.86.012116},
  url = {https://link.aps.org/doi/10.1103/PhysRevA.86.012116}
}

@article{DiCandia:2023,
	title = {Critical parametric quantum sensing},
	volume = {9},
	copyright = {2023 The Author(s)},
	issn = {2056-6387},
	url = {https://www.nature.com/articles/s41534-023-00690-z},
	doi = {10.1038/s41534-023-00690-z},
	number = {1},
	journal = {npj Quantum Information},
	publisher = {Nature Publishing Group},
	author = {Di Candia, R. and Minganti, F. and Petrovnin, K. V. and Paraoanu, G. S. and Felicetti, S.},
	month = mar,
	year = {2023},
	pages = {23},
}

@article{Gorini:1976,
	title = {Completely positive dynamical semigroups of {N}‐level systems},
	volume = {17},
	issn = {0022-2488},
	url = {https://doi.org/10.1063/1.522979},
	doi = {10.1063/1.522979},
	number = {5},
	journal = {Journal of Mathematical Physics},
	author = {Gorini, Vittorio and Kossakowski, Andrzej and Sudarshan, E. C. G.},
	month = may,
	year = {1976},
	pages = {821--825},
}

@article{Lindblad:1976,
	title = {On the generators of quantum dynamical semigroups},
	volume = {48},
	issn = {1432-0916},
	url = {https://doi.org/10.1007/BF01608499},
	doi = {10.1007/BF01608499},
	number = {2},
	journal = {Communications in Mathematical Physics},
	author = {Lindblad, G.},
	month = jun,
	year = {1976},
	pages = {119--130},
}

@article{Prosen:2008,
	title = {Third quantization: a general method to solve master equations for quadratic open {Fermi} systems},
	volume = {10},
	issn = {1367-2630},
	url = {https://doi.org/10.1088/1367-2630/10/4/043026},
	doi = {10.1088/1367-2630/10/4/043026},
	number = {4},
	journal = {New Journal of Physics},
	author = {Prosen, Tomaž},
	month = apr,
	year = {2008},
	pages = {043026},
}

@article{Nigro:2019,
doi = {10.1088/1742-5468/ab0c1c},
url = {https://doi.org/10.1088/1742-5468/ab0c1c},
year = {2019},
month = {apr},
publisher = {IOP Publishing and SISSA},
volume = {2019},
number = {4},
pages = {043202},
author = {Nigro, Davide},
title = {On the uniqueness of the steady-state solution of the Lindblad–Gorini–Kossakowski–Sudarshan equation},
journal = {Journal of Statistical Mechanics: Theory and Experiment},
}

@article{Dourado:2026,
  title = {Two-site Kitaev sweet spots evolving into topological islands},
  author = {Dourado, Rodrigo A. and Egues, J. Carlos and Penteado, Poliana H.},
  journal = {Phys. Rev. B},
  volume = {113},
  issue = {3},
  pages = {035432},
  numpages = {13},
  year = {2026},
  month = {Jan},
  publisher = {American Physical Society},
  doi = {10.1103/wptk-lvc5},
  url = {https://link.aps.org/doi/10.1103/wptk-lvc5}
}

@article{Dourado:2025,
  title = {Majorana sweet spots in three-site Kitaev chains},
  author = {Dourado, Rodrigo A. and Leijnse, Martin and Souto, Rub\'en Seoane},
  journal = {Phys. Rev. B},
  volume = {111},
  issue = {23},
  pages = {235409},
  numpages = {12},
  year = {2025},
  month = {Jun},
  publisher = {American Physical Society},
  doi = {10.1103/PhysRevB.111.235409},
  url = {https://link.aps.org/doi/10.1103/PhysRevB.111.235409}
}

@article{Lieu:2020,
  title = {Tenfold Way for Quadratic Lindbladians},
  author = {Lieu, Simon and McGinley, Max and Cooper, Nigel R.},
  journal = {Phys. Rev. Lett.},
  volume = {124},
  issue = {4},
  pages = {040401},
  numpages = {6},
  year = {2020},
  month = {Jan},
  publisher = {American Physical Society},
  doi = {10.1103/PhysRevLett.124.040401},
  url = {https://link.aps.org/doi/10.1103/PhysRevLett.124.040401}
}

@article{Mcginley:2020,
	title = {Fragility of time-reversal symmetry protected topological phases},
	volume = {16},
	copyright = {2020 The Author(s), under exclusive licence to Springer Nature Limited},
	issn = {1745-2481},
	url = {https://www.nature.com/articles/s41567-020-0956-z},
	doi = {10.1038/s41567-020-0956-z},
	number = {12},
	urldate = {2026-11-04},
	journal = {Nature Physics},
	publisher = {Nature Publishing Group},
	author = {McGinley, Max and Cooper, Nigel R.},
	month = dec,
	year = {2020},
	pages = {1181--1183},
}

@article{Wakatsuki:2014,
  title = {Fermion fractionalization to Majorana fermions in a dimerized Kitaev superconductor},
  author = {Wakatsuki, Ryohei and Ezawa, Motohiko and Tanaka, Yukio and Nagaosa, Naoto},
  journal = {Phys. Rev. B},
  volume = {90},
  issue = {1},
  pages = {014505},
  numpages = {11},
  year = {2014},
  month = {Jul},
  publisher = {American Physical Society},
  doi = {10.1103/PhysRevB.90.014505},
  url = {https://link.aps.org/doi/10.1103/PhysRevB.90.014505}
}

@article{Zhang:2018,
  title = {Characterization of Topological States via Dual Multipartite Entanglement},
  author = {Zhang, Yu-Ran and Zeng, Yu and Fan, Heng and You, J. Q. and Nori, Franco},
  journal = {Phys. Rev. Lett.},
  volume = {120},
  issue = {25},
  pages = {250501},
  numpages = {7},
  year = {2018},
  month = {Jun},
  publisher = {American Physical Society},
  doi = {10.1103/PhysRevLett.120.250501},
  url = {https://link.aps.org/doi/10.1103/PhysRevLett.120.250501}
}

@article{Altland:1997,
  title = {Nonstandard symmetry classes in mesoscopic normal-superconducting hybrid structures},
  author = {Altland, Alexander and Zirnbauer, Martin R.},
  journal = {Phys. Rev. B},
  volume = {55},
  issue = {2},
  pages = {1142--1161},
  numpages = {0},
  year = {1997},
  month = {Jan},
  publisher = {American Physical Society},
  doi = {10.1103/PhysRevB.55.1142},
  url = {https://link.aps.org/doi/10.1103/PhysRevB.55.1142}
}

@article{DasSarma:2012,
  title = {Splitting of the zero-bias conductance peak as smoking gun evidence for the existence of the Majorana mode in a superconductor-semiconductor nanowire},
  author = {Das Sarma, S. and Sau, Jay D. and Stanescu, Tudor D.},
  journal = {Phys. Rev. B},
  volume = {86},
  issue = {22},
  pages = {220506(R)},
  numpages = {5},
  year = {2012},
  month = {Dec},
  publisher = {American Physical Society},
  doi = {10.1103/PhysRevB.86.220506},
  url = {https://link.aps.org/doi/10.1103/PhysRevB.86.220506}
}

@article{Leumer:2020,
doi = {10.1088/1361-648X/ab8bf9},
url = {https://doi.org/10.1088/1361-648X/ab8bf9},
year = {2020},
month = {aug},
publisher = {IOP Publishing},
volume = {32},
number = {44},
pages = {445502},
author = {Leumer, Nico and Marganska, Magdalena and Muralidharan, Bhaskaran and Grifoni, Milena},
title = {Exact eigenvectors and eigenvalues of the finite Kitaev chain and its topological properties},
journal = {Journal of Physics: Condensed Matter},
}

@article{Kitaev:2001,
	title = {Unpaired {Majorana} fermions in quantum wires},
	volume = {44},
	issn = {1063-7869},
	url = {https://dx.doi.org/10.1070/1063-7869/44/10S/S29},
	doi = {10.1070/1063-7869/44/10S/S29},
	number = {10S},
	journal = {Physics-Uspekhi},
	author = {Kitaev, A. Yu},
	month = oct,
	year = {2001},
	pages = {131},
}

@article{Dvir:2023,
	title = {Realization of a minimal {Kitaev} chain in coupled quantum dots},
	volume = {614},
	copyright = {2023 The Author(s), under exclusive licence to Springer Nature Limited},
	issn = {1476-4687},
	url = {https://www.nature.com/articles/s41586-022-05585-1},
	doi = {10.1038/s41586-022-05585-1},
	number = {7948},
	journal = {Nature},
	publisher = {Nature Publishing Group},
	author = {Dvir, Tom and Wang, Guanzhong and van Loo, Nick and Liu, Chun-Xiao and Mazur, Grzegorz P. and Bordin, Alberto and ten Haaf, Sebastiaan L. D. and Wang, Ji-Yin and van Driel, David and Zatelli, Francesco and Li, Xiang and Malinowski, Filip K. and Gazibegovic, Sasa and Badawy, Ghada and Bakkers, Erik P. A. M. and Wimmer, Michael and Kouwenhoven, Leo P.},
	month = feb,
	year = {2023},
	pages = {445--450},
}

@article{Zhang:2026,
  title = {Gate Reflectometry in a Minimal Kitaev Chain Device},
  author = {Zhang, Yining and Kulesh, Ivan and ten Haaf, Sebastiaan L.D. and van Loo, Nick and Zatelli, Francesco and Degroote, Tijl and Prosko, Christian G. and Goswami, Srijit},
  journal = {PRX Quantum},
  volume = {7},
  issue = {2},
  pages = {020317},
  numpages = {7},
  year = {2026},
  month = {Apr},
  publisher = {American Physical Society},
  doi = {10.1103/7367-wbp9},
  url = {https://link.aps.org/doi/10.1103/7367-wbp9}
}

@article{TenHaaf:2024,
	title = {A two-site {Kitaev} chain in a two-dimensional electron gas},
	volume = {630},
	copyright = {2024 The Author(s), under exclusive licence to Springer Nature Limited},
	issn = {1476-4687},
	url = {https://www.nature.com/articles/s41586-024-07434-9},
	doi = {10.1038/s41586-024-07434-9},
	number = {8016},
	urldate = {2026-07-05},
	journal = {Nature},
	publisher = {Nature Publishing Group},
	author = {ten Haaf, Sebastiaan L. D. and Wang, Qingzhen and Bozkurt, A. Mert and Liu, Chun-Xiao and Kulesh, Ivan and Kim, Philip and Xiao, Di and Thomas, Candice and Manfra, Michael J. and Dvir, Tom and Wimmer, Michael and Goswami, Srijit},
	month = jun,
	year = {2024},
	pages = {329--334},
}

@article{Bordin:2023,
  title = {Tunable Crossed Andreev Reflection and Elastic Cotunneling in Hybrid Nanowires},
  author = {Bordin, Alberto and Wang, Guanzhong and Liu, Chun-Xiao and ten Haaf, Sebastiaan L. D. and van Loo, Nick and Mazur, Grzegorz P. and Xu, Di and van Driel, David and Zatelli, Francesco and Gazibegovic, Sasa and Badawy, Ghada and Bakkers, Erik P. A. M. and Wimmer, Michael and Kouwenhoven, Leo P. and Dvir, Tom},
  journal = {Phys. Rev. X},
  volume = {13},
  issue = {3},
  pages = {031031},
  numpages = {9},
  year = {2023},
  month = {Sep},
  publisher = {American Physical Society},
  doi = {10.1103/PhysRevX.13.031031},
  url = {https://link.aps.org/doi/10.1103/PhysRevX.13.031031}
}

@article{Sarkar:2022,
  title = {Free-Fermionic Topological Quantum Sensors},
  author = {Sarkar, Saubhik and Mukhopadhyay, Chiranjib and Alase, Abhijeet and Bayat, Abolfazl},
  journal = {Phys. Rev. Lett.},
  volume = {129},
  issue = {9},
  pages = {090503},
  numpages = {6},
  year = {2022},
  month = {Aug},
  publisher = {American Physical Society},
  doi = {10.1103/PhysRevLett.129.090503},
  url = {https://link.aps.org/doi/10.1103/PhysRevLett.129.090503}
}

@article{DiFresco:2026,
	title = {Quantum {Fisher} information and imperfect detection in a monitored fermion chain},
	volume = {11},
	issn = {2058-9565},
	url = {https://doi.org/10.1088/2058-9565/aeba12},
	doi = {10.1088/2058-9565/aeba12},
	number = {4},
	urldate = {2026-12-15},
	journal = {Quantum Science and Technology},
	publisher = {IOP Publishing},
	author = {Fresco, Giovanni Di and Valenti, Davide and Carollo, Angelo},
	month = nov,
	year = {2026},
	pages = {0450b8},
}

@article{Sarma:2015,
	title = {Majorana zero modes and topological quantum computation},
	volume = {1},
	copyright = {2015 The Author(s)},
	issn = {2056-6387},
	url = {https://www.nature.com/articles/npjqi20151},
	doi = {10.1038/npjqi.2015.1},
	number = {1},
	journal = {npj Quantum Information},
	publisher = {Nature Publishing Group},
	author = {Sarma, Sankar Das and Freedman, Michael and Nayak, Chetan},
	month = oct,
	year = {2015},
	pages = {15001},
}

@article{Banchi:2014,
  title = {Quantum information-geometry of dissipative quantum phase transitions},
  author = {Banchi, Leonardo and Giorda, Paolo and Zanardi, Paolo},
  journal = {Phys. Rev. E},
  volume = {89},
  issue = {2},
  pages = {022102},
  numpages = {10},
  year = {2014},
  month = {Feb},
  publisher = {American Physical Society},
  doi = {10.1103/PhysRevE.89.022102},
  url = {https://link.aps.org/doi/10.1103/PhysRevE.89.022102}
}

@article{Pezze:2017,
  title = {Multipartite Entanglement in Topological Quantum Phases},
  author = {Pezz\`e, Luca and Gabbrielli, Marco and Lepori, Luca and Smerzi, Augusto},
  journal = {Phys. Rev. Lett.},
  volume = {119},
  issue = {25},
  pages = {250401},
  numpages = {6},
  year = {2017},
  month = {Dec},
  publisher = {American Physical Society},
  doi = {10.1103/PhysRevLett.119.250401},
  url = {https://link.aps.org/doi/10.1103/PhysRevLett.119.250401}
}

@article{Montenegro:2025,
	series = {Review: {Quantum} metrology and sensing with many-body systems},
	title = {Review: {Quantum} metrology and sensing with many-body systems},
	volume = {1134},
	issn = {0370-1573},
	url = {https://www.sciencedirect.com/science/article/pii/S0370157325001565},
	doi = {10.1016/j.physrep.2025.05.005},
	journal = {Physics Reports},
	author = {Montenegro, Victor and Mukhopadhyay, Chiranjib and Yousefjani, Rozhin and Sarkar, Saubhik and Mishra, Utkarsh and Paris, Matteo G. A. and Bayat, Abolfazl},
	month = jul,
	year = {2025},
	pages = {1--62},
}

@article{Budich:2020,
  title = {Non-Hermitian Topological Sensors},
  author = {Budich, Jan Carl and Bergholtz, Emil J.},
  journal = {Phys. Rev. Lett.},
  volume = {125},
  issue = {18},
  pages = {180403},
  numpages = {7},
  year = {2020},
  month = {Oct},
  publisher = {American Physical Society},
  doi = {10.1103/PhysRevLett.125.180403},
  url = {https://link.aps.org/doi/10.1103/PhysRevLett.125.180403}
}

@article{Koch:2022,
  title = {Quantum non-Hermitian topological sensors},
  author = {Koch, Florian and Budich, Jan Carl},
  journal = {Phys. Rev. Res.},
  volume = {4},
  issue = {1},
  pages = {013113},
  numpages = {8},
  year = {2022},
  month = {Feb},
  publisher = {American Physical Society},
  doi = {10.1103/PhysRevResearch.4.013113},
  url = {https://link.aps.org/doi/10.1103/PhysRevResearch.4.013113}
}

@article{Giovannetti:2006,
  title = {Quantum Metrology},
  author = {Giovannetti, Vittorio and Lloyd, Seth and Maccone, Lorenzo},
  journal = {Phys. Rev. Lett.},
  volume = {96},
  issue = {1},
  pages = {010401},
  numpages = {4},
  year = {2006},
  month = {Jan},
  publisher = {American Physical Society},
  doi = {10.1103/PhysRevLett.96.010401},
  url = {https://link.aps.org/doi/10.1103/PhysRevLett.96.010401}
}

@article{Degen:2017,
  title = {Quantum sensing},
  author = {Degen, C. L. and Reinhard, F. and Cappellaro, P.},
  journal = {Rev. Mod. Phys.},
  volume = {89},
  issue = {3},
  pages = {035002},
  numpages = {39},
  year = {2017},
  month = {Jul},
  publisher = {American Physical Society},
  doi = {10.1103/RevModPhys.89.035002},
  url = {https://link.aps.org/doi/10.1103/RevModPhys.89.035002}
}

@article{Giovannetti:2004,
	title = {Quantum-{Enhanced} {Measurements}: {Beating} the {Standard} {Quantum} {Limit}},
	volume = {306},
	url = {https://www.science.org/doi/10.1126/science.1104149},
	doi = {10.1126/science.1104149},
	number = {5700},
	journal = {Science},
	publisher = {American Association for the Advancement of Science},
	author = {Giovannetti, Vittorio and Lloyd, Seth and Maccone, Lorenzo},
	month = nov,
	year = {2004},
	pages = {1330--1336},
}

@article{Braunstein:1994,
  title = {Statistical distance and the geometry of quantum states},
  author = {Braunstein, Samuel L. and Caves, Carlton M.},
  journal = {Phys. Rev. Lett.},
  volume = {72},
  issue = {22},
  pages = {3439--3443},
  numpages = {0},
  year = {1994},
  month = {May},
  publisher = {American Physical Society},
  doi = {10.1103/PhysRevLett.72.3439},
  url = {https://link.aps.org/doi/10.1103/PhysRevLett.72.3439}
}

@article{Paris:2009,
author = {Paris, Matteo G. A.},
title = {Quantum Estimation for Quantum Technology},
journal = {International Journal of Quantum Information},
volume = {07},
number = {supp01},
pages = {125-137},
year = {2009},
doi = {10.1142/S0219749909004839},
URL = {https://doi.org/10.1142/S0219749909004839},
}

@article{Kwon:2019,
  title = {Nonclassicality as a Quantifiable Resource for Quantum Metrology},
  author = {Kwon, Hyukjoon and Tan, Kok Chuan and Volkoff, Tyler and Jeong, Hyunseok},
  journal = {Phys. Rev. Lett.},
  volume = {122},
  issue = {4},
  pages = {040503},
  numpages = {6},
  year = {2019},
  month = {Feb},
  publisher = {American Physical Society},
  doi = {10.1103/PhysRevLett.122.040503},
  url = {https://link.aps.org/doi/10.1103/PhysRevLett.122.040503}
}

@article{Frowis:2011,
  title = {Stable Macroscopic Quantum Superpositions},
  author = {Fr\"owis, F. and D\"ur, W.},
  journal = {Phys. Rev. Lett.},
  volume = {106},
  issue = {11},
  pages = {110402},
  numpages = {4},
  year = {2011},
  month = {Mar},
  publisher = {American Physical Society},
  doi = {10.1103/PhysRevLett.106.110402},
  url = {https://link.aps.org/doi/10.1103/PhysRevLett.106.110402}
}

@article{Roy:2008,
  title = {Exponentially Enhanced Quantum Metrology},
  author = {Roy, S. M. and Braunstein, Samuel L.},
  journal = {Phys. Rev. Lett.},
  volume = {100},
  issue = {22},
  pages = {220501},
  numpages = {4},
  year = {2008},
  month = {Jun},
  publisher = {American Physical Society},
  doi = {10.1103/PhysRevLett.100.220501},
  url = {https://link.aps.org/doi/10.1103/PhysRevLett.100.220501}
}

@article{Zanardi:2006,
  title = {Ground state overlap and quantum phase transitions},
  author = {Zanardi, Paolo and Paunkovi\ifmmode \acute{c}\else \'{c}\fi{}, Nikola},
  journal = {Phys. Rev. E},
  volume = {74},
  issue = {3},
  pages = {031123},
  numpages = {6},
  year = {2006},
  month = {Sep},
  publisher = {American Physical Society},
  doi = {10.1103/PhysRevE.74.031123},
  url = {https://link.aps.org/doi/10.1103/PhysRevE.74.031123}
}

@article{Zanardi:2007,
  title = {Mixed-state fidelity and quantum criticality at finite temperature},
  author = {Zanardi, Paolo and Quan, H. T. and Wang, Xiaoguang and Sun, C. P.},
  journal = {Phys. Rev. A},
  volume = {75},
  issue = {3},
  pages = {032109},
  numpages = {7},
  year = {2007},
  month = {Mar},
  publisher = {American Physical Society},
  doi = {10.1103/PhysRevA.75.032109},
  url = {https://link.aps.org/doi/10.1103/PhysRevA.75.032109}
}

@article{Andreev:2021,
	title = {Emergence and control of complex behaviors in driven systems of interacting qubits with dissipation},
	volume = {7},
	copyright = {2021 The Author(s)},
	issn = {2056-6387},
	url = {https://www.nature.com/articles/s41534-020-00339-1},
	doi = {10.1038/s41534-020-00339-1},
	number = {1},
	urldate = {2026-06-01},
	journal = {npj Quantum Information},
	publisher = {Nature Publishing Group},
	author = {Andreev, A. V. and Balanov, A. G. and Fromhold, T. M. and Greenaway, M. T. and Hramov, A. E. and Li, W. and Makarov, V. V. and Zagoskin, A. M.},
	month = jan,
	year = {2021},
	pages = {1},
}

@article{Montenegro:2021,
  title = {Global Sensing and Its Impact for Quantum Many-Body Probes with Criticality},
  author = {Montenegro, Victor and Mishra, Utkarsh and Bayat, Abolfazl},
  journal = {Phys. Rev. Lett.},
  volume = {126},
  issue = {20},
  pages = {200501},
  numpages = {6},
  year = {2021},
  month = {May},
  publisher = {American Physical Society},
  doi = {10.1103/PhysRevLett.126.200501},
  url = {https://link.aps.org/doi/10.1103/PhysRevLett.126.200501}
}

@article{Hotter:2024,
  title = {Combining Critical and Quantum Metrology},
  author = {Hotter, Christoph and Ritsch, Helmut and Gietka, Karol},
  journal = {Phys. Rev. Lett.},
  volume = {132},
  issue = {6},
  pages = {060801},
  numpages = {8},
  year = {2024},
  month = {Feb},
  publisher = {American Physical Society},
  doi = {10.1103/PhysRevLett.132.060801},
  url = {https://link.aps.org/doi/10.1103/PhysRevLett.132.060801}
}

@article{Chu:2021,
  title = {Dynamic Framework for Criticality-Enhanced Quantum Sensing},
  author = {Chu, Yaoming and Zhang, Shaoliang and Yu, Baiyi and Cai, Jianming},
  journal = {Phys. Rev. Lett.},
  volume = {126},
  issue = {1},
  pages = {010502},
  numpages = {7},
  year = {2021},
  month = {Jan},
  publisher = {American Physical Society},
  doi = {10.1103/PhysRevLett.126.010502},
  url = {https://link.aps.org/doi/10.1103/PhysRevLett.126.010502}
}

@article{Minganti:2018,
  title = {Spectral theory of Liouvillians for dissipative phase transitions},
  author = {Minganti, Fabrizio and Biella, Alberto and Bartolo, Nicola and Ciuti, Cristiano},
  journal = {Phys. Rev. A},
  volume = {98},
  issue = {4},
  pages = {042118},
  numpages = {13},
  year = {2018},
  month = {Oct},
  publisher = {American Physical Society},
  doi = {10.1103/PhysRevA.98.042118},
  url = {https://link.aps.org/doi/10.1103/PhysRevA.98.042118}
}

@article{Casteels:2017,
  title = {Critical dynamical properties of a first-order dissipative phase transition},
  author = {Casteels, W. and Fazio, R. and Ciuti, C.},
  journal = {Phys. Rev. A},
  volume = {95},
  issue = {1},
  pages = {012128},
  numpages = {5},
  year = {2017},
  month = {Jan},
  publisher = {American Physical Society},
  doi = {10.1103/PhysRevA.95.012128},
  url = {https://link.aps.org/doi/10.1103/PhysRevA.95.012128}
}

@article{Mori:2020,
  title = {Resolving a Discrepancy between Liouvillian Gap and Relaxation Time in Boundary-Dissipated Quantum Many-Body Systems},
  author = {Mori, Takashi and Shirai, Tatsuhiko},
  journal = {Phys. Rev. Lett.},
  volume = {125},
  issue = {23},
  pages = {230604},
  numpages = {6},
  year = {2020},
  month = {Dec},
  publisher = {American Physical Society},
  doi = {10.1103/PhysRevLett.125.230604},
  url = {https://link.aps.org/doi/10.1103/PhysRevLett.125.230604}
}

@article{Fink:2018,
	title = {Signatures of a dissipative phase transition in photon correlation measurements},
	volume = {14},
	copyright = {2017 The Author(s)},
	issn = {1745-2481},
	url = {https://www.nature.com/articles/s41567-017-0020-9},
	doi = {10.1038/s41567-017-0020-9},
	number = {4},
	journal = {Nature Physics},
	publisher = {Nature Publishing Group},
	author = {Fink, Thomas and Schade, Anne and Höfling, Sven and Schneider, Christian and Imamoglu, Ataç},
	month = apr,
	year = {2018},
	pages = {365--369},
}

@article{McDonald:2020,
	title = {Exponentially-enhanced quantum sensing with non-{Hermitian} lattice dynamics},
	volume = {11},
	copyright = {2020 The Author(s)},
	issn = {2041-1723},
	url = {https://www.nature.com/articles/s41467-020-19090-4},
	doi = {10.1038/s41467-020-19090-4},
	number = {1},
	urldate = {2026-06-01},
	journal = {Nature Communications},
	publisher = {Nature Publishing Group},
	author = {McDonald, Alexander and Clerk, Aashish A.},
	month = oct,
	year = {2020},
	pages = {5382},
}

@article{Chen:2021,
  title = {Quantum Jumps in the Non-Hermitian Dynamics of a Superconducting Qubit},
  author = {Chen, Weijian and Abbasi, Maryam and Joglekar, Yogesh N. and Murch, Kater W.},
  journal = {Phys. Rev. Lett.},
  volume = {127},
  issue = {14},
  pages = {140504},
  numpages = {6},
  year = {2021},
  month = {Sep},
  publisher = {American Physical Society},
  doi = {10.1103/PhysRevLett.127.140504},
  url = {https://link.aps.org/doi/10.1103/PhysRevLett.127.140504}
}

@article{Chen:2022,
  title={Decoherence-induced exceptional points in a dissipative superconducting qubit},
  author={Chen, Weijian and Abbasi, Maryam and Ha, Byung and Erdamar, Serra and Joglekar, Yogesh N. and Murch, Kater W.},
  journal={Phys. Rev. Lett.},
  volume={128},
  number={11},
  pages={110402},
  year={2022},
  publisher={APS},
  doi={10.1103/PhysRevLett.128.110402}
}

@article{Almanakly:2026,
  title={Probing Sensitivity Near a Quantum Exceptional Point Using Waveguide Quantum Electrodynamics},
  author={Almanakly, Aziza and Assouly, R{\'e}ouven and Kang, Harry Hanlim and Gingras, Michael and Niedzielski, Bethany M. and Stickler, Hannah and Schwartz, Mollie E. and Serniak, Kyle and Hays, Max and Grover, Jeffrey A. and others},
  journal={Phys. Rev. Lett.},
  volume={136},
  number={18},
  pages={183601},
  year={2026},
  publisher={APS},
  doi={10.1103/gd4s-fgwt}
}

@article{Danon:2020,
  title = {Nonlocal Conductance Spectroscopy of Andreev Bound States: Symmetry Relations and BCS Charges},
  author = {Danon, Jeroen and Hellenes, Anna Birk and Hansen, Esben Bork and Casparis, Lucas and Higginbotham, Andrew P. and Flensberg, Karsten},
  journal = {Phys. Rev. Lett.},
  volume = {124},
  issue = {3},
  pages = {036801},
  numpages = {6},
  year = {2020},
  month = {Jan},
  publisher = {American Physical Society},
  doi = {10.1103/PhysRevLett.124.036801},
  url = {https://link.aps.org/doi/10.1103/PhysRevLett.124.036801}
}

@article{Abbasi:2026,
  title = {Quantum simulation of two-level $PT$-symmetric systems using Hermitian Hamiltonians},
  author = {Abbasi, Maryam and Aydo\ifmmode \breve{g}\else \u{g}\fi{}an, Koray and Schlimgen, Anthony W. and Head-Marsden, Kade},
  journal = {Phys. Rev. Res.},
  volume = {8},
  issue = {1},
  pages = {013034},
  numpages = {9},
  year = {2026},
  month = {Jan},
  publisher = {American Physical Society},
  doi = {10.1103/gwbz-mbfw},
  url = {https://link.aps.org/doi/10.1103/gwbz-mbfw}
}

@article{Haga:2021,
  title = {Liouvillian Skin Effect: Slowing Down of Relaxation Processes without Gap Closing},
  author = {Haga, Taiki and Nakagawa, Masaya and Hamazaki, Ryusuke and Ueda, Masahito},
  journal = {Phys. Rev. Lett.},
  volume = {127},
  issue = {7},
  pages = {070402},
  numpages = {7},
  year = {2021},
  month = {Aug},
  publisher = {American Physical Society},
  doi = {10.1103/PhysRevLett.127.070402},
  url = {https://link.aps.org/doi/10.1103/PhysRevLett.127.070402}
}

@article{Puig:2025,
  title = {From Dynamical to Steady-State Many-Body Metrology: Precision Limits and Their Attainability with Two-Body Interactions},
  author = {Puig, Ricard and Sekatski, Pavel and Erdman, Paolo Andrea and Abiuso, Paolo and Calsamiglia, John and Perarnau-Llobet, Mart\'{\i}},
  journal = {PRX Quantum},
  volume = {6},
  issue = {3},
  pages = {030309},
  numpages = {35},
  year = {2025},
  month = {Jul},
  publisher = {American Physical Society},
  doi = {10.1103/PRXQuantum.6.030309},
  url = {https://link.aps.org/doi/10.1103/PRXQuantum.6.030309}
}

@article{Bardyn:2013,
doi = {10.1088/1367-2630/15/8/085001},
url = {https://doi.org/10.1088/1367-2630/15/8/085001},
year = {2013},
month = {aug},
publisher = {IOP Publishing},
volume = {15},
number = {8},
pages = {085001},
author = {Bardyn, C-E and Baranov, M A and Kraus, C V and Rico, E and İmamoğlu, A and Zoller, P and Diehl, S},
title = {Topology by dissipation},
journal = {New Journal of Physics},
}

@article{Aydogan:2025,
  title = {Stabilizing steady-state properties of open quantum systems with parameter engineering},
  author = {Aydo\ifmmode \breve{g}\else \u{g}\fi{}an, Koray and Schlimgen, Anthony W. and Head-Marsden, Kade},
  journal = {Phys. Rev. Res.},
  volume = {7},
  issue = {2},
  pages = {023057},
  numpages = {9},
  year = {2025},
  month = {Apr},
  publisher = {American Physical Society},
  doi = {10.1103/PhysRevResearch.7.023057},
  url = {https://link.aps.org/doi/10.1103/PhysRevResearch.7.023057}
}

@article{Chu:2026,
  title = {Reconfigurable Dissipative Entanglement between Many Spin Ensembles: From Robust Quantum Sensing to Many-Body State Engineering},
  author = {Chu, Anjun and Mamaev, Mikhail and Koppenh\"ofer, Martin and Yuan, Ming and Clerk, Aashish A.},
  journal = {Phys. Rev. X},
  volume = {16},
  issue = {2},
  pages = {021047},
  numpages = {30},
  year = {2026},
  month = {Jun},
  publisher = {American Physical Society},
  doi = {10.1103/qdh9-2pc7},
  url = {https://link.aps.org/doi/10.1103/qdh9-2pc7}
}

@article{Bai:2021,
  title = {Generating Stable Spin Squeezing by Squeezed-Reservoir Engineering},
  author = {Bai, Si-Yuan and An, Jun-Hong},
  journal = {Phys. Rev. Lett.},
  volume = {127},
  issue = {8},
  pages = {083602},
  numpages = {7},
  year = {2021},
  month = {Aug},
  publisher = {American Physical Society},
  doi = {10.1103/PhysRevLett.127.083602},
  url = {https://link.aps.org/doi/10.1103/PhysRevLett.127.083602}
}

@misc{Monras:2013,
      title={Phase space formalism for quantum estimation of Gaussian states}, 
      author={Alex Monras},
      year={2013},
      eprint={1303.3682},
      archivePrefix={arXiv},
      primaryClass={quant-ph},
      url={https://arxiv.org/abs/1303.3682}, 
}

@misc{Melo:2026,
      title={Stochastic Quantum Information Geometry and Speed Limits at the Trajectory Level}, 
      author={Pedro B. Melo and Pedro V. Paraguassú and Sílvio M. Duarte Queirós and Fernando Iemini and Mauro Paternostro and Welles A. M. Morgado},
      year={2026},
      eprint={2601.12475},
      archivePrefix={arXiv},
      primaryClass={quant-ph},
}

@article{Chatterjee:2026,
	title = {Even–odd splitting of the {Gaussian} quantum {Fisher} information: from symplectic geometry to metrology},
	volume = {11},
	issn = {2058-9565},
	shorttitle = {Even–odd splitting of the {Gaussian} quantum {Fisher} information},
	url = {https://doi.org/10.1088/2058-9565/ae92ac},
	doi = {10.1088/2058-9565/ae92ac},
	number = {4},
	urldate = {2026-11-12},
	journal = {Quantum Science and Technology},
	publisher = {IOP Publishing},
	author = {Chatterjee, Kaustav and Pandit, Tanmoy and Singh, Varinder and Chattopadhyay, Pritam and Andersen, Ulrik Lund},
	month = aug,
	year = {2026},
	pages = {045005},
}

@article{Barthel:2022,
doi = {10.1088/1742-5468/ac8e5c},
url = {https://doi.org/10.1088/1742-5468/ac8e5c},
year = {2022},
month = {nov},
publisher = {IOP Publishing and SISSA},
volume = {2022},
number = {11},
pages = {113101},
author = {Barthel, Thomas and Zhang, Yikang},
title = {Solving quasi-free and quadratic Lindblad master equations for open fermionic and bosonic systems},
journal = {Journal of Statistical Mechanics: Theory and Experiment},
}

@article{Hackl:2021,
	title = {Bosonic and fermionic Gaussian states from Kähler structures},
	pages = {025},
	author = {Hackl, Lucas and Bianchi, Eugenio},
	journal = {SciPost Phys. Core},
	volume = {4},
	year = {2021},
	publisher = {SciPost},
	doi = {10.21468/SciPostPhysCore.4.3.025},
	url = {https://scipost.org/10.21468/SciPostPhysCore.4.3.025}
}

@article{Lowdin:1950,
	title = {On the {Non}‐{Orthogonality} {Problem} {Connected} with the {Use} of {Atomic} {Wave} {Functions} in the {Theory} of {Molecules} and {Crystals}},
	volume = {18},
	issn = {0021-9606},
	url = {https://doi.org/10.1063/1.1747632},
	doi = {10.1063/1.1747632},
	number = {3},
	journal = {The Journal of Chemical Physics},
	author = {Löwdin, Per‐Olov},
	month = mar,
	year = {1950},
	pages = {365--375},
}

@article{Abiuso:2025,
  title = {Fundamental Limits of Metrology at Thermal Equilibrium},
  author = {Abiuso, Paolo and Sekatski, Pavel and Calsamiglia, John and Perarnau-Llobet, Mart\'{\i}},
  journal = {Phys. Rev. Lett.},
  volume = {134},
  issue = {1},
  pages = {010801},
  numpages = {7},
  year = {2025},
  month = {Jan},
  publisher = {American Physical Society},
  doi = {10.1103/PhysRevLett.134.010801},
  url = {https://link.aps.org/doi/10.1103/PhysRevLett.134.010801}
}

@article{Raghunandan:2018,
  title = {High-Density Quantum Sensing with Dissipative First Order Transitions},
  author = {Raghunandan, Meghana and Wrachtrup, J\"org and Weimer, Hendrik},
  journal = {Phys. Rev. Lett.},
  volume = {120},
  issue = {15},
  pages = {150501},
  numpages = {6},
  year = {2018},
  month = {Apr},
  publisher = {American Physical Society},
  doi = {10.1103/PhysRevLett.120.150501},
  url = {https://link.aps.org/doi/10.1103/PhysRevLett.120.150501}
}

@article{Fernandez-Lorenzo:2017,
  title = {Quantum sensing close to a dissipative phase transition: Symmetry breaking and criticality as metrological resources},
  author = {Fern\'andez-Lorenzo, Samuel and Porras, Diego},
  journal = {Phys. Rev. A},
  volume = {96},
  issue = {1},
  pages = {013817},
  numpages = {10},
  year = {2017},
  month = {Jul},
  publisher = {American Physical Society},
  doi = {10.1103/PhysRevA.96.013817},
  url = {https://link.aps.org/doi/10.1103/PhysRevA.96.013817}
}

@article{Baumann:2010,
	title = {Dicke quantum phase transition with a superfluid gas in an optical cavity},
	volume = {464},
	copyright = {2010 Macmillan Publishers Limited. All rights reserved},
	issn = {1476-4687},
	doi = {10.1038/nature09009},
	number = {7293},
	journal = {Nature},
	publisher = {Nature Publishing Group},
	author = {Baumann, Kristian and Guerlin, Christine and Brennecke, Ferdinand and Esslinger, Tilman},
	month = apr,
	year = {2010},
	pages = {1301--1306},
}

@article{Alipour:2014,
  title = {Quantum Metrology in Open Systems: Dissipative Cram\'er-Rao Bound},
  author = {Alipour, S. and Mehboudi, M. and Rezakhani, A. T.},
  journal = {Phys. Rev. Lett.},
  volume = {112},
  issue = {12},
  pages = {120405},
  numpages = {6},
  year = {2014},
  month = {Mar},
  publisher = {American Physical Society},
  doi = {10.1103/PhysRevLett.112.120405},
  url = {https://link.aps.org/doi/10.1103/PhysRevLett.112.120405}
}

@article{Mishra:2021,
  title = {Driving Enhanced Quantum Sensing in Partially Accessible Many-Body Systems},
  author = {Mishra, Utkarsh and Bayat, Abolfazl},
  journal = {Phys. Rev. Lett.},
  volume = {127},
  issue = {8},
  pages = {080504},
  numpages = {7},
  year = {2021},
  month = {Aug},
  publisher = {American Physical Society},
  doi = {10.1103/PhysRevLett.127.080504},
  url = {https://link.aps.org/doi/10.1103/PhysRevLett.127.080504}
}

@article{Jafari:2017,
  title = {Loschmidt Echo Revivals: Critical and Noncritical},
  author = {Jafari, R. and Johannesson, Henrik},
  journal = {Phys. Rev. Lett.},
  volume = {118},
  issue = {1},
  pages = {015701},
  numpages = {5},
  year = {2017},
  month = {Jan},
  publisher = {American Physical Society},
  doi = {10.1103/PhysRevLett.118.015701},
  url = {https://link.aps.org/doi/10.1103/PhysRevLett.118.015701}
}

@article{Zhou:2018,
  title = {Dynamical quantum phase transitions in non-Hermitian lattices},
  author = {Zhou, Longwen and Wang, Qing-hai and Wang, Hailong and Gong, Jiangbin},
  journal = {Phys. Rev. A},
  volume = {98},
  issue = {2},
  pages = {022129},
  numpages = {15},
  year = {2018},
  month = {Aug},
  publisher = {American Physical Society},
  doi = {10.1103/PhysRevA.98.022129},
  url = {https://link.aps.org/doi/10.1103/PhysRevA.98.022129}
}

@article{Jing:2024,
  title = {Biorthogonal Dynamical Quantum Phase Transitions in Non-Hermitian Systems},
  author = {Jing, Yecheng and Dong, Jian-Jun and Zhang, Yu-Yu and Hu, Zi-Xiang},
  journal = {Phys. Rev. Lett.},
  volume = {132},
  issue = {22},
  pages = {220402},
  numpages = {7},
  year = {2024},
  month = {May},
  publisher = {American Physical Society},
  doi = {10.1103/PhysRevLett.132.220402},
  url = {https://link.aps.org/doi/10.1103/PhysRevLett.132.220402}
}

@article{Jiang:2022,
  title = {Floquet Spin Amplification},
  author = {Jiang, Min and Qin, Yushu and Wang, Xin and Wang, Yuanhong and Su, Haowen and Peng, Xinhua and Budker, Dmitry},
  journal = {Phys. Rev. Lett.},
  volume = {128},
  issue = {23},
  pages = {233201},
  numpages = {7},
  year = {2022},
  month = {Jun},
  publisher = {American Physical Society},
  doi = {10.1103/PhysRevLett.128.233201},
  url = {https://link.aps.org/doi/10.1103/PhysRevLett.128.233201}
}

@article{Gonzales:2022,
  title = {Dynamical quantum phase transition in diamond: Applications in quantum metrology},
  author = {Gonz\'alez, Francisco J. and Norambuena, Ariel and Coto, Ra\'ul},
  journal = {Phys. Rev. B},
  volume = {106},
  issue = {1},
  pages = {014313},
  numpages = {12},
  year = {2022},
  month = {Jul},
  publisher = {American Physical Society},
  doi = {10.1103/PhysRevB.106.014313},
  url = {https://link.aps.org/doi/10.1103/PhysRevB.106.014313}
}

@article{Guan:2021,
  title = {Identifying and harnessing dynamical phase transitions for quantum-enhanced sensing},
  author = {Guan, Q. and Lewis-Swan, R. J.},
  journal = {Phys. Rev. Res.},
  volume = {3},
  issue = {3},
  pages = {033199},
  numpages = {14},
  year = {2021},
  month = {Aug},
  publisher = {American Physical Society},
  doi = {10.1103/PhysRevResearch.3.033199},
  url = {https://link.aps.org/doi/10.1103/PhysRevResearch.3.033199}
}

@article{Manshouri:2025,
  doi = {10.22331/q-2025-07-11-1793},
  url = {https://doi.org/10.22331/q-2025-07-11-1793},
  title = {Quantum {E}nhanced {S}ensitivity through {M}any-{B}ody {B}loch {O}scillations},
  author = {Manshouri, Hassan and Zarei, Moslem and Abdi, Mehdi and Bose, Sougato and Bayat, Abolfazl},
  journal = {{Quantum}},
  issn = {2521-327X},
  publisher = {{Verein zur F{\"{o}}rderung des Open Access Publizierens in den Quantenwissenschaften}},
  volume = {9},
  pages = {1793},
  month = jul,
  year = {2025}
}

@article{Montenegro:2022,
  title = {Sequential Measurements for Quantum-Enhanced Magnetometry in Spin Chain Probes},
  author = {Montenegro, Victor and Jones, Gareth Si\^on and Bose, Sougato and Bayat, Abolfazl},
  journal = {Phys. Rev. Lett.},
  volume = {129},
  issue = {12},
  pages = {120503},
  numpages = {7},
  year = {2022},
  month = {Sep},
  publisher = {American Physical Society},
  doi = {10.1103/PhysRevLett.129.120503},
  url = {https://link.aps.org/doi/10.1103/PhysRevLett.129.120503}
}

@article{Zhou:2020,
  title = {Quantum Metrology with Strongly Interacting Spin Systems},
  author = {Zhou, Hengyun and Choi, Joonhee and Choi, Soonwon and Landig, Renate and Douglas, Alexander M. and Isoya, Junichi and Jelezko, Fedor and Onoda, Shinobu and Sumiya, Hitoshi and Cappellaro, Paola and Knowles, Helena S. and Park, Hongkun and Lukin, Mikhail D.},
  journal = {Phys. Rev. X},
  volume = {10},
  issue = {3},
  pages = {031003},
  numpages = {9},
  year = {2020},
  month = {Jul},
  publisher = {American Physical Society},
  doi = {10.1103/PhysRevX.10.031003},
  url = {https://link.aps.org/doi/10.1103/PhysRevX.10.031003}
}

@article{Van-Loo:2026,
	title = {Single-shot parity readout of a minimal {Kitaev} chain},
	volume = {650},
	copyright = {2026 The Author(s), under exclusive licence to Springer Nature Limited},
	issn = {1476-4687},
	url = {https://www.nature.com/articles/s41586-025-09927-7},
	doi = {10.1038/s41586-025-09927-7},
	number = {8101},
	journal = {Nature},
	publisher = {Nature Publishing Group},
	author = {van Loo, Nick and Zatelli, Francesco and Steffensen, Gorm O. and Roovers, Bart and Wang, Guanzhong and Van Caekenberghe, Thomas and Bordin, Alberto and van Driel, David and Zhang, Yining and Huisman, Wietze D. and Badawy, Ghada and Bakkers, Erik P. A. M. and Mazur, Grzegorz P. and Aguado, Ramón and Kouwenhoven, Leo P.},
	month = feb,
	year = {2026},
	pages = {334--339},
}

@article{Gergs:2016,
  title = {Topological order in the Kitaev/Majorana chain in the presence of disorder and interactions},
  author = {Gergs, Niklas M. and Fritz, Lars and Schuricht, Dirk},
  journal = {Phys. Rev. B},
  volume = {93},
  issue = {7},
  pages = {075129},
  numpages = {8},
  year = {2016},
  month = {Feb},
  publisher = {American Physical Society},
  doi = {10.1103/PhysRevB.93.075129},
  url = {https://link.aps.org/doi/10.1103/PhysRevB.93.075129}
}

@article{Altland:2021,
  title = {Symmetry Classes of Open Fermionic Quantum Matter},
  author = {Altland, Alexander and Fleischhauer, Michael and Diehl, Sebastian},
  journal = {Phys. Rev. X},
  volume = {11},
  issue = {2},
  pages = {021037},
  numpages = {27},
  year = {2021},
  month = {May},
  publisher = {American Physical Society},
  doi = {10.1103/PhysRevX.11.021037},
  url = {https://link.aps.org/doi/10.1103/PhysRevX.11.021037}
}

@article{Virtanen:2020,
  author  = {Virtanen, Pauli and Gommers, Ralf and Oliphant, Travis E. and
            Haberland, Matt and Reddy, Tyler and Cournapeau, David and
            Burovski, Evgeni and Peterson, Pearu and Weckesser, Warren and
            Bright, Jonathan and {van der Walt}, St{\'e}fan J. and
            Brett, Matthew and Wilson, Joshua and Millman, K. Jarrod and
            Mayorov, Nikolay and Nelson, Andrew R. J. and Jones, Eric and
            Kern, Robert and Larson, Eric and Carey, C J and
            Polat, {\.I}lhan and Feng, Yu and Moore, Eric W. and
            {VanderPlas}, Jake and Laxalde, Denis and Perktold, Josef and
            Cimrman, Robert and Henriksen, Ian and Quintero, E. A. and
            Harris, Charles R. and Archibald, Anne M. and
            Ribeiro, Ant{\^o}nio H. and Pedregosa, Fabian and
            {van Mulbregt}, Paul and {SciPy 1.0 Contributors}},
  title   = {{{SciPy} 1.0: Fundamental Algorithms for Scientific
            Computing in Python}},
  journal = {Nature Methods},
  year    = {2020},
  volume  = {17},
  pages   = {261--272},
  adsurl  = {https://rdcu.be/b08Wh},
  doi     = {10.1038/s41592-019-0686-2},
}

@article{Deng:2026,
  title = {Dissipation-driven topological phase transitions in open quantum systems independent of system Hamiltonian},
  author = {Deng, Tian-Shu and Yang, Fan},
  journal = {Phys. Rev. B},
  volume = {113},
  issue = {2},
  pages = {024312},
  numpages = {8},
  year = {2026},
  month = {Jan},
  publisher = {American Physical Society},
  doi = {10.1103/3wcr-sxtz},
  url = {https://link.aps.org/doi/10.1103/3wcr-sxtz}
}

@misc{suppmat,
  title  = {Supplementary Material for ``Characterizing quantum metrological resources in quadratic Lindbladians and dissipation-enabled enhancement''},
  author = {Aydo\ifmmode \breve{g}\else \u{g}\fi{}an, Koray and Burnell, Fiona J. and Schlimgen, Anthony W. and Head-Marsden, Kade},
  year   = {2026},
}

\end{document}


\title{Supplementary Material for ``Characterizing quantum metrological resources and dissipation-induced enhancement in quadratic Lindbladians"}

\author{Koray Aydo\u{g}an}
\affiliation{School of Physics and Astronomy, University of Minnesota, Minneapolis, Minnesota 55455 USA}
\affiliation{Center for Computational Quantum Physics, Flatiron Institute, 162 5th Avenue, New York, New York 10010 USA}
\author{Fiona J. Burnell}
\affiliation{School of Physics and Astronomy, University of Minnesota, Minneapolis, Minnesota 55455 USA}
\author{Kade Head-Marsden}
\affiliation{School of Physics and Astronomy, University of Minnesota, Minneapolis, Minnesota 55455 USA}
\affiliation{Department of Chemistry and Chemical Theory Center, University of Minnesota, Minneapolis, Minnesota 55455 USA}
\author{Anthony W. Schlimgen}
\affiliation{Department of Chemistry and Chemical Theory Center, University of Minnesota, Minneapolis, Minnesota 55455 USA}
\email{aws@umn.edu}

\maketitle

\tableofcontents

\section{Steady State Solution}
The Kitaev chain Hamiltonian that is expressed in the main text and jump operators can be written in the Majorana basis $\hat{f}_{2k-1} = \hat{a}_k + \hat{a}^\dag_k, \ \hat{f}_{2k} = i (\hat{a}^\dag_k- \hat{a}_k )$,
\begin{equation}
    \hat{H} = \frac{i}{4}\sum_{k, j=1}^{2N} \hat{f}_k h_{k j}\hat{f}_j; \quad \hat{C}_k = \sum_{j=1}^{2N} l_{k, j}\hat{f}_j,
\end{equation}
where $h$ and $l$ are the matrix elements of the Hamiltonian and decay rates, respectively. By defining,
\begin{align}
    M &= l^{\top} l^*, \\
    \notag
    X &= -h + 4\mathrm{Re}(M),\\
    \notag
    Y &= - 8\textrm{Im}(M),
\end{align} 
and, assuming pure and finite loss ($\gamma_g=0$, with $\gamma_l>0$), the Lyapunov equation for the steady state is expressed as 
\begin{equation}\label{si-eq:lyapunov-ss}
    [h, \Gamma] - 2\gamma_l \Gamma - Y=0.
\end{equation}

By expressing $\Gamma$ in the Hamiltonian eigenbasis
\begin{align}
    c_{ab} = \langle u_a |\Gamma|u_b\rangle, \qquad Y_{ab} = \langle u_a |Y|u_b\rangle,
\end{align}
we can find,
\begin{align}
    c_{ab} = -\frac{Y_{ab}}{2\gamma_l + i(\epsilon_a - \epsilon_b)} \qquad 
    \Gamma = -\sum_{a, b}  \frac{Y_{ab}}{2\gamma_l + i(\epsilon_a - \epsilon_b)} |u_a\rangle\langle u_b|,
\end{align}
where $|u_a\rangle$, and $\epsilon_a$ are the eigenvectors and eigenvalues of the Hamiltonian $h$, respectively, satisfying $h|u_a\rangle = -i\epsilon_a |u_a\rangle$.

For the model considered here, $\partial_\mu h = -\Omega$, with $\Omega = \sum_i \Omega_{2i-1, 2i} = \bigoplus_{i=1}^{N}\begin{pmatrix}0&1\\-1&0\end{pmatrix}$, and $Y = 2\gamma_l\,\Omega$, which is independent of $\mu$.  Differentiating Eq.~\ref{si-eq:lyapunov-ss} with respect to $\mu$ gives
\begin{equation} 
    [h,\partial_\mu\Gamma] - [\Omega,\Gamma] - 2\gamma_l\partial_\mu\Gamma = 0,
\end{equation}
where $(\Omega_{pq})_{jk} =  \delta_{jp}\delta_{kq} - \delta_{jq}\delta_{kp}$. Importantly, this equation has the same form with Eq.~\ref{si-eq:lyapunov-ss} with $Y\rightarrow [\Omega, \Gamma]$. Hence
\begin{align}\label{si-eq:dGamma}
    \partial_\mu \Gamma &=  \sum_{a, b}  -\frac{\langle u_a|[\Omega, \Gamma]|u_b\rangle}{2\gamma_l + i(\epsilon_a - \epsilon_b)}|u_a\rangle\langle u_b|,
\end{align}
where the matrix elements of the numerator in Eq.~\ref{si-eq:dGamma} can be expressed as,
\begin{align}
    &[\Omega, \Gamma]_{ab} = \sum_c (\Omega_{ac}c_{cb} - c_{ac}\Omega_{cb})\\
    \notag
    &= \Omega_{ab}(c_{bb} - c_{aa}) + c_{ab}(\Omega_{aa}-\Omega_{bb}) + \sum_{c \neq a, b} (\Omega_{ac}c_{cb} - c_{ac}\Omega_{cb}).
\end{align}

\section{Chiral Symmetry Violation}
A distinctive feature of the Kitaev chain Hamiltonian is the presence of chiral symmetry $S$.  In the Majorana basis, the chiral symmetry operator can be represented by the matrix $\mathcal{S}=\bigoplus_{i=1}^{N}\begin{pmatrix}1&0\\0&-1\end{pmatrix}$ , and $\mathcal{S} = \mathcal{S}^\dagger$ and $\mathcal{S}^2 = \mathds{1}$.  The action of chiral symmetry on the operators in Eq. \ref{si-eq:lyapunov-ss} follows from the relations 
\begin{equation}
    \mathcal{S}h \mathcal{S} = -h, \qquad \mathcal{S}\Omega\mathcal{S} = -\Omega \implies \mathcal{S}Y\mathcal{S} = -Y .
\end{equation}

The action of chiral symmetry on the solutions to Eq. \ref{si-eq:lyapunov-ss} can be deduced from
\begin{equation} \label{si-eq:SgammaS}
    [ h, \mathcal{S} \Gamma \mathcal{S} ] - 2\gamma_l \mathcal{S}\Gamma \mathcal{S} -  Y= \mathcal{S}( \mathcal{S} h \mathcal{S} \Gamma - \Gamma \mathcal{S} h \mathcal{S} - 2\gamma_l \Gamma -  \mathcal{S}Y\mathcal{S} ) \mathcal{S} =- \mathcal{S}([ h ,\Gamma ]  + 2\gamma_l \Gamma -   Y ) \mathcal{S}.
\end{equation}
Thus we can see that if $\Gamma$ is a steady-state solution, at non-zero dissipation $S \Gamma S$ is {\it not} a solution, and thus $S \Gamma S \neq \pm \Gamma$.

It is convenient to decompose $\Gamma$ as,
\begin{align}
    \Gamma = \Gamma_\textrm{comm} + \Gamma_\textrm{anti-comm} &= \tfrac{1}{2}\left(\Gamma + \mathcal{S}\Gamma\mathcal{S}\right) + \tfrac{1}{2}\left(\Gamma - \mathcal{S}\Gamma\mathcal{S}\right)\\
    \mathcal{S} \Gamma_\textrm{comm} \mathcal{S} = \Gamma_\textrm{comm} \ , &\quad \mathcal{S} \Gamma_\textrm{anti-comm} \mathcal{S} = - \Gamma_\textrm{anti-comm}
\end{align}
In the dissipationless case (or more generally, when chiral symmetry is present), $\Gamma_\textrm{comm} = 0$ as fermion correlators on the same sub-lattice vanish. 

Using $\mathcal{S}^2 =\mathds{1}$,
\begin{align}
    \{\Gamma, \mathcal{S}\} = \mathcal{S}(\Gamma + \mathcal{S}\Gamma \mathcal{S}) = 2\mathcal{S}\Gamma_\textrm{comm}; \qquad
    ||\{\Gamma, \mathcal{S}\}|| = 2||\Gamma_\textrm{comm}||,
\end{align}
where the second relation holds because $\mathcal{S}$ is unitary and does not affect the norm.  Hence $||\{\Gamma, \mathcal{S}\}||$ is a good measure of chiral symmetry breaking.

The Lyapunov equations for $\Gamma$ and $\Gamma' = \mathcal{S}\Gamma \mathcal{S}$ are thus (see Eq. (\ref{si-eq:SgammaS}))
\begin{align} \label{si-eq:Both}
    [h, \Gamma]-2\gamma_l \Gamma - Y =0,  \ \ \ -[h, \Gamma']-2\gamma_l \Gamma' + Y =0.
\end{align}
We can see that these are the same equation, up to a flipped sign in the damping term. So, we find,
\begin{align}
    \langle u_a | [h, \Gamma']|u_b\rangle = -i (\epsilon_a-\epsilon_b)c'_{ab},
\end{align}
where
\begin{align}
    c'_{ab} = \langle u_a |\Gamma'|u_b\rangle.
\end{align}
Hence,
\begin{align}
    \Gamma' =  \sum_{a, b} \frac{Y_{ab}}{2\gamma_l -i(\epsilon_a - \epsilon_b)}|u_a\rangle\langle u_b|.
\end{align}

For brevity, we define $x = (\epsilon_a-\epsilon_b)/2\gamma_l$,
\begin{align}
    c_{ab} = \frac{-\Omega_{ab}}{1 + ix} &\qquad c'_{ab} = \frac{\Omega_{ab}}{1-ix}
    \end{align}
From these, we find the matrix elements of both components of $\Gamma$ in the energy eigenbasis,
    \begin{align} \label{si-eq:Gcac}
   \langle u_a |\Gamma_{\textrm{comm}} |u_b\rangle  = \frac{c_{ab}+ c'_{ab}}{2} = \frac{ix\Omega_{ab}}{1+x^2} &\qquad  \langle u_a |\Gamma_{\textrm{anti-comm}} |u_b\rangle  = \frac{c_{ab} - c'_{ab}}{2} = \frac{-\Omega_{ab}}{1+x^2} \ .
\end{align}

Hence, 
\begin{align}
    ||\{\Gamma, \mathcal{S}\}||^2 = 4\sum_{ab} \frac{|\Omega_{ab}|^2 x^2}{(1+x^2)^2} = 16\gamma_l^2\sum_{ab}\frac{(\epsilon_a-\epsilon_b)^2 |\Omega_{ab}|^2}{(4\gamma_l^2 +(\epsilon_a -\epsilon_b)^2)^2}.
\end{align}

We can also use Eq. (\ref{si-eq:Both}) to write the equations that determine $\Gamma_{\textrm{comm}}$ and $\Gamma_{\textrm{anti-comm}}$ directly. Using $\Gamma = \Gamma_{\textrm{comm}} + \Gamma_{\textrm{anti-comm}}$, $\Gamma'=\Gamma_{\textrm{comm}} - \Gamma_{\textrm{anti-comm}}$, we have,
\begin{align}
    [h, \Gamma_\textrm{anti-comm}] = 2\gamma_l \Gamma_\textrm{comm}\qquad
    [h, \Gamma_\textrm{comm}] - 2\gamma_l \Gamma_\textrm{anti-comm} - Y = 0,
\end{align}
which, evidently, are solved by Eq.~\ref{si-eq:Gcac}.

To evaluate the QFI, we are interested in the matrix elements
\begin{equation}
  \langle u_a |   [\Omega, \Gamma_\alpha] | u_b \rangle  = \sum_c \Omega_{a,c} \Gamma_{c,b} - \Gamma_{a,c} \Omega_{c,b}.   
\end{equation}
Using Eq.~\ref{si-eq:Gcac} to evaluate these individually for the cases $\alpha=$anti-comm, comm, we find the following explicit expressions for the contribution of the symmetric and anti-symmetric components of the covariance matrix
\begin{align}
  \langle u_a |   [\Omega, \Gamma_\textrm{anti-comm}] | u_b \rangle  &= \sum_c \left ( -\Omega_{a,c}\frac{4 \gamma_l^2 \Omega _{c,b} }{4 \gamma_l^2 + ( \epsilon_c - \epsilon_b)^2} + \frac{4 \gamma_l^2 \Omega _{a,c} }{4 \gamma_l^2 + ( \epsilon_a - \epsilon_c)^2} \Omega_{c,b}    \right )  \\
  \notag
  & = -4 \gamma_l^2 \sum_c \Omega_{a,c} \Omega_{c,b} \left( \frac{1 }{4 \gamma_l^2 + ( \epsilon_c - \epsilon_b)^2} - \frac{1}{4 \gamma_l^2 + ( \epsilon_a - \epsilon_c)^2}  \right ) \\
 \langle u_a |   [\Omega, \Gamma_\textrm{comm}] | u_b \rangle  &= \sum_c \left ( \Omega_{a,c}\frac{ 2i\gamma_l ( \epsilon_c - \epsilon_b) \Omega _{c,b} }{4 \gamma_l^2 + ( \epsilon_c - \epsilon_b)^2} - \frac{2i\gamma_l (\epsilon_a - \epsilon_c) \Omega _{a,c} }{4 \gamma_l^2 + ( \epsilon_a - \epsilon_c)^2} \Omega_{c,b}    \right )  \\
 \notag
 & = 2 i \gamma_l \sum_c \Omega_{a,c} \Omega_{c,b} \left( \frac{ \epsilon_c - \epsilon_b }{4 \gamma_l^2 + ( \epsilon_c - \epsilon_b)^2} - \frac{ \epsilon_a - \epsilon_c}{4 \gamma_l^2 + ( \epsilon_a - \epsilon_c)^2}  \right).
\end{align}

To measure how much  chiral symmetry breaking contributes to the QFI response, our channel decomposition can be used. Consider the response in a channel $\alpha$ due to a  shift in the parameter $\theta$; this is described by 
\begin{equation}
\text{QFI}_{\alpha} = \textrm{Tr} \left ( \partial_\theta \Gamma \times  [ \Omega_{\alpha}, \Gamma] \right). 
\end{equation}
The action of $ \Omega_{A,D} $  on fermions is to rotate fermions between different sub-lattices.  On linear combinations of fermion operators, this clearly anti-commutes with the action of the sub-lattice symmetry $\mathcal{S}$.  In contrast $ \Omega_{B,C}$ rotates between pairs of fermions on the same sub-lattice, and hence commutes with $\mathcal{S}$.  
Since $\mathcal{S}^2 = \mathds{1}$, we find 
\begin{align}
 &\mathcal{S} [ \Omega_{A,D}, \Gamma_{\textrm{comm}}] \mathcal{S} =  [ \mathcal{S} \Omega_{A,D}\mathcal{S} , \mathcal{S} \Gamma_{\textrm{comm}}\mathcal{S} ] = - [ \Omega_{A,D}, \Gamma_{\textrm{comm}}] \\ 
\notag
& \mathcal{S} [ \Omega_{A,D}, \Gamma_{\textrm{anti-comm}}] \mathcal{S} =  [ \mathcal{S} \Omega_{A,D}\mathcal{S} , \mathcal{S} \Gamma_{\textrm{anti-comm}}\mathcal{S} ] =  [ \Omega_{A,D}, \Gamma_{\textrm{anti-comm}}]\\ 
\notag
& \mathcal{S} [ \Omega_{B,C}, \Gamma_{\textrm{comm}}] \mathcal{S} =  [ \mathcal{S} \Omega_{B,C}\mathcal{S} , \mathcal{S} \Gamma_{\textrm{comm}}\mathcal{S} ] =  [ \Omega_{B,C}, \Gamma_{\textrm{comm}}]\\ 
\notag
& \mathcal{S} [ \Omega_{B,C}, \Gamma_{\textrm{anti-comm}}] \mathcal{S} =  [ \mathcal{S} \Omega_{B,C}\mathcal{S} , \mathcal{S} \Gamma_{\textrm{anti-comm}}\mathcal{S} ] =  -[ \Omega_{B,C}, \Gamma_{\textrm{anti-comm}}].
\end{align}

Suppose a matrix $W$ anti-commutes with $\mathcal{S}$. Then,
\begin{equation}
    \text{Tr}(W) =  \text{Tr}(W \mathcal{S}^2) =  \text{Tr}(\mathcal{S} W \mathcal{S}) = -  \text{Tr}(\mathcal{S}^2 W) = -  \text{Tr}(W).
\end{equation}
Thus a matrix $W$ that anti-commutes with $\mathcal{S}$ must be traceless. 

From this, we conclude that the following are non-vanishing
\begin{align}
    &\textrm{Tr}(\partial_\mu \Gamma_{\textrm{anti-comm}} \times [\Omega_{A,D}, \Gamma_{\textrm{comm}}])  \\ 
    \notag
&\textrm{Tr} (\partial_\mu \Gamma_{\textrm{comm}} \times [\Omega_{A,D}, \Gamma_{\textrm{anti-comm}}]) \\ 
\notag
&\textrm{Tr} (\partial_\mu \Gamma_{\textrm{anti-comm}} \times [ \Omega_{B,C},  \Gamma_{\textrm{anti-comm}}]) \\
\notag
&\textrm{Tr} (\partial_\mu \Gamma_{\textrm{comm}} \times [\Omega_{B, C}, \Gamma_{\textrm{comm}}] )
\end{align}
In the dissipationless case, where $\Gamma_{\textrm{comm}} =0$, only the third line is non-vanishing, and the system can show a response only in the $B$ and $C$ channels. The contributions of the $A$ and $D$ channels, which are non-vanishing only when both $\Gamma_{\textrm{comm}}$ and $\Gamma_{\textrm{anti-comm}}$ are non-zero, thus provide a measure of the chiral symmetry breaking in the steady-state density matrix. We note that this conclusion also holds for the Bures metric used in the channel decomposition. For any matrices $P$ and $Q$, $d_B(P, Q)=\textrm{Tr}\big(P^{\top}\mathcal{K}^{-1}(Q)\big)$ with $\mathcal{K}(Q)=Q+\Gamma Q\Gamma$, which in the eigenbasis of $i\Gamma$ multiplies each element $\tilde{Q}_{ij}$ by $1-\lambda_i\lambda_j$. For $\Gamma_\textrm{comm}=0$, $\mathcal{K}$ takes matrices that commute (anti-commute) with $\mathcal{S}$ to matrices that commute (anti-commute) with $\mathcal{S}$, so the trace argument above applies unchanged and $d_B(\partial_\mu\Gamma,[\Omega_{A,D},\Gamma])=0$ in the dissipationless case.

\section{Details on L\"{o}wdin Symmetric Orthogonalization}
We decompose the QFI into rotations through a chosen distance $d$, the total population shifts, and a residual ($T_\textrm{res}$) containing generators coupling sites with distance greater than $d$, 
\begin{align}
    T_\textrm{res} = \partial_\theta \Gamma - T_\textrm{pop} - T_\textrm{rot}\\
    T_\textrm{rot} =  \sum_P T_P,
\end{align}
where the channel of each generator set  $P\in \{A, B, C, D\}$. Since the response channels are not mutually orthogonal, we orthonormalize them by L\"{o}wdin symmetric orthogonalization by defining~\cite{Lowdin:1950}
\begin{align}
    T_P = \sum_{jk}c_{P, jk}\bar{T}_{P, jk} \qquad c_{P, jk} = d_B(\bar{T}_{P, jk}, \partial_\theta \Gamma)
\end{align}
with the orthonormalized responses
\begin{equation}
    \bar{T}_{P, jk} = \sum_{Q, lm} \mathcal{N}^{-1}_{Q, lm} T_{Q, lm} (G^{-1/2})_{Q,lm; P,jk},
\end{equation}
where 
\begin{align}\label{si-eq:lowdin-gram}
    \mathcal{N}_{P, jk} = \sqrt{d_B(T_{P, jk}, T_{P, jk})}\qquad G_{Q,lm; P,jk} = \frac{d_B(T_{Q, lm}, T_{P, jk})}{\mathcal{N}_{Q, lm} \mathcal{N}_{P, jk}}.
\end{align}
After this orthogonalization, we can compute the contribution of each channel to the total QFI,
\begin{align}
    F_Q = \frac{1}{2}\bigg( d_B(T_\textrm{pop}, T_\textrm{pop}) + \sum_{P,Q} d_B(T_P, T_Q) + d_B(T_\textrm{res}, T_\textrm{res})\bigg),
\end{align}
where the last term is present for a truncated set of generators. Different generator sets can produce the same change of $\Gamma$, their responses share directions and $G$ becomes singular; the cross terms $P\neq Q$ below come from these shared directions and vanish otherwise. In order to resolve this, we replace $G^{-1/2}$ with $(G+\eta\, g_{\max}\mathds{1})^{-1/2}$, with $g_{\max}$ the largest eigenvalue of $G$ and $\eta=10^{-12}$, which gives the same channels as the pseudo-inverse. Unlike sequential orthogonalization methods, such as Gram-Schmidt and the singular value decomposition, which assigns each shared direction to whichever set comes first, or orthogonalization in the Hilbert-Schmidt metric, which leaves cross terms even between independent responses, L\"{o}wdin orthogonalization in $d_B$ treats all generators symmetrically.

\section{Additional Details About $\mu=0$ and the Hamiltonian Trivial Phase}
\begin{figure}[H]
    \centering
    \includegraphics[width=0.49\linewidth]{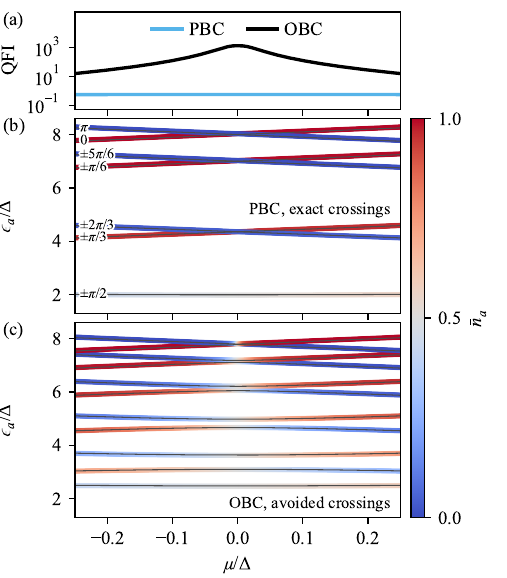}
    \includegraphics[width=0.49\linewidth]{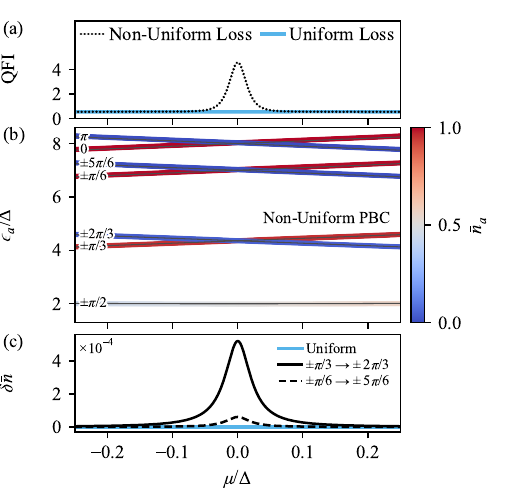}
    \caption{QFI and level occupancies near $\mu=0$ along $J/\Delta=4$ for an $N=12$ site chain. Left: uniform loss. (a) QFI under OBC (black) and PBC (blue). (b) and (c) The single-particle energies $\epsilon_a>0$, with eigenvectors $u_a$, under (b) PBC and (c) OBC, colored by the occupancy $\bar{n}_a$ of each level in the steady state. Right: PBC with a defect in the dissipator. Energy bands are labeled by their momentum eigenvalues. (a) QFI with uniform and non-uniform loss. (b) The single-particle energies colored by $\bar{n}_a$ as on the left. (c) Occupation leaked between the two levels at each crossing.}
    \label{fig:occupancy}
\end{figure}

To follow the steady state through the crossings near $\mu=0$, we assign an occupancy to each single-particle eigenstate $|u_a\rangle$ of the Hamiltonian. The covariance matrix is diagonalized by the free-fermion modes $\hat{\alpha}_k = \tfrac{1}{\sqrt{2}}\sum_j v_{k,j}\hat f_{j}$, where $i\Gamma|v_k\rangle=\lambda_k|v_k\rangle$ and $j$ runs over the $2N$ Majorana operators of the chain. The occupations $n_k=\langle\hat \alpha_k^\dagger\hat \alpha_k\rangle$ are related to the eigenvalues by $\lambda_k=1-2n_k$. Since $\Gamma$ is real and anti-symmetric, $|v_k^*\rangle$ is also an eigenvector, with eigenvalue $-\lambda_k$, which corresponds to $\hat \alpha_k^\dagger$ and the occupation $n_k$, while $|v_k\rangle$ corresponds to $\hat \alpha_k$ and the occupation $1-n_k$. The occupation of the $a^{th}$ level is thus
\begin{align}\label{eq:occupancy}
    \bar n_a=\sum_{k=1}^{N}\Big(|\langle v_k^*|u_a\rangle|^2\,n_k+|\langle v_k|u_a\rangle|^2\,(1-n_k)\Big)=\frac{1}{2}\big(1+\langle u_a|i\Gamma|u_a\rangle\big).
\end{align}
The occupancy of a single particle levels is therefore set by the corresponding diagonal element of $\Gamma$ in the eigenbasis of the Hamiltonian. Figure~\ref{fig:occupancy} shows the levels near $\mu=0$ colored by $\bar n_a$. Under PBC, each level maintains a constant occupancy through the exact crossings.
In particular, when the channel is pure fermion loss, the hole-like bands, whose energy increases with $\mu$, are almost completely occupied, while the particle-like bands are almost completely empty.  Under OBC, the sub-lattice symmetry at $\mu=0$ leads to an avoided crossing between a particle-like and a hole-like band.  At $\mu=0$ the energy eigenstates are therefore neither particle-like nor hole-like in character, and fermion loss    gives every level $\bar{n}_a=1/2$. In addition, because the energy eigenstates are not particle-hole polarized, dissipation generates coherences $\Gamma_{ab}$ between different energy levels at these crossings, which lead to the QFI peaks. Because states with positive $\partial \epsilon/\partial \mu$ are always preferentially occupied, the upper and lower energy bands exchange their occupancies across each avoided crossing.  

To understand the system-size dependence of the fan lines that result from these crossings, we consider the origin of the crossings at $\mu=0$.  In terms of the length of the chain, multiple crossings observed at $\mu=0$ are a result of an additional sub-lattice symmetry~\cite{Wakatsuki:2014}, with the Majorana operators separating into two decoupled chains, each with alternating bonds $J+\Delta$ and $J-\Delta$~\cite{Leumer:2020}. $\delta\mu$ couples the two chains, so that the crossings at $\mu=0$ are between levels of different chains. For even $N$, one chain has weak bonds at both ends and the other strong bonds, so that the levels of the two chains differ slightly and form nearly degenerate pairs within the same reflection sector. Thus, each pair forms an avoided crossing at $\mu=0$, whose gap decreases with $N$. On the other hand, for odd $N$, each chain has one weak and one strong end, so that the two chains are mirror images of each other. Their levels are then exactly degenerate at $\mu=0$ and belong to opposite reflection sectors, so that they cross exactly and yield comparably lower QFI.

\begin{figure}[H]
    \centering
    \includegraphics[width=0.49\linewidth]{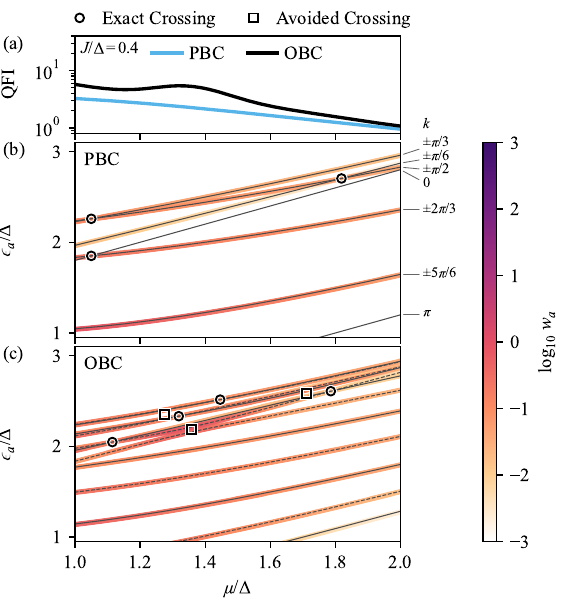}
    \includegraphics[width=0.49\linewidth]{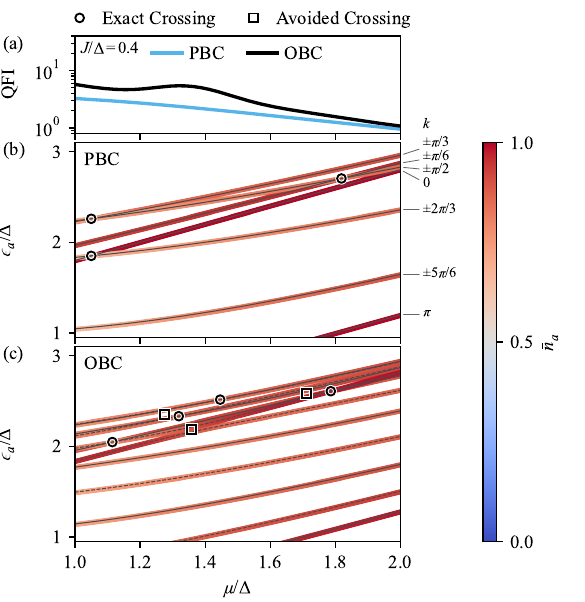}
    \caption{QFI, response, and occupancies of the levels outside the topological phase along $J/\Delta=0.4$ for an $N=12$ site chain with uniform loss. In both the left and right figures, (a) shows the QFI under OBC (black) and PBC (blue), and (b) and (c) show the single-particle energies $\epsilon_a>0$, with eigenvectors $u_a$, under (b) PBC and (c) OBC. The levels are colored on the left by $w_a$ over the positive-energy levels $b$, and on the right by the occupancy $\bar{n}_a$ of each level in the steady state. Solid and dashed lines in (c) denote eigenvectors for which $\mathcal{R}|u_a\rangle=\pm|u_a\rangle$, respectively, where $\mathcal{R}$ denotes reflection symmetry. Circles denote exact crossings between different reflection symmetry sectors, and squares denote avoided crossings within one sector.}
    \label{fig:trivial}
\end{figure}

As emphasized in the main text, level crossings also occur outside the topological phase. Equating the dispersion for two momenta, two PBC levels cross at
\begin{equation}
    \mu=-\Big(J-\frac{\Delta^2}{J}\Big)(\cos k_a+\cos k_b),
\end{equation}
which allows crossings with $|\mu|>2J$ only for $J<\Delta/\sqrt2$ as shown in Fig.~\ref{fig:trivial}. As in the topological phase, the crossings are exact under PBC, whereas under OBC they are avoided within one reflection sector. However, all levels now rise with $\mu$ and, since $\bar n_a=(1+\partial_\mu\epsilon_a)/2$, are mostly filled. The crossing levels therefore carry similar occupancies, so that the numerator of Eq.~\ref{si-eq:dGamma} remains small even at the avoided crossings, and the QFI shows no sharp peaks.

\section{Particle-Hole Polarization}
The occupancy of each level follows from its particle-hole character. Writing the Bogoliubov quasiparticle of level $a$ as $\hat{d}_a^\dagger=\frac{1}{\sqrt2}\sum_l u_{a,l}\hat{f}_l$ and using $\hat{f}_{2j-1}=\hat{a}_j+\hat{a}_j^\dagger$ and $\hat{f}_{2j}=i(\hat{a}_j^\dagger-\hat{a}_j)$, we obtain
\begin{equation}
    \hat{d}_a^\dagger=\sum_j\big(\phi_{a,j}\hat{a}_j^\dagger+\chi_{a,j}\hat{a}_j\big),\qquad \phi_{a,j}=\frac{u_{a,2j-1}+iu_{a,2j}}{\sqrt2},\qquad \chi_{a,j}=\frac{u_{a,2j-1}-iu_{a,2j}}{\sqrt2},
\end{equation}
with particle and hole weights
\begin{equation}
    |\phi_a|^2=\sum_j|\phi_{a,j}|^2,\qquad |\chi_a|^2=\sum_j|\chi_{a,j}|^2,\qquad |\phi_a|^2+|\chi_a|^2=1 .
\end{equation}
Since $\mu$ couples to the particle number, it enters the Bogoliubov--de Gennes Hamiltonian as $-\mu\tau_z$, where $\tau_z$ acts in particle-hole space. Correspondingly, $\partial_\mu h=-\Omega$ acts only within the pair of Majorana operators on each site, where $\partial_\mu(ih)=-i\Omega$ plays the role of $-\tau_z$ in particle-hole space. As $ih$ is Hermitian with $ih|u_a\rangle=\epsilon_a|u_a\rangle$, the Hellmann-Feynman theorem gives the slope of each level as
\begin{equation}
    \frac{\partial\epsilon_a}{\partial\mu}=\langle u_a|i\partial_\mu h|u_a\rangle+\epsilon_a\,\partial_\mu\langle u_a|u_a\rangle=-\langle u_a|i\Omega|u_a\rangle=2\,\mathrm{Im}\sum_j u_{a,2j-1}^*u_{a,2j}=|\chi_a|^2-|\phi_a|^2,
    \label{eq:slope}
\end{equation}
where the second term vanishes since $\langle u_a|u_a\rangle=1$, so that hole-like levels rise and particle-like levels fall with $\mu$~\cite{Danon:2020, Dourado:2026}.

In the Majorana basis, with $\hat{a}_j=(\hat{f}_{2j-1}+i\hat{f}_{2j})/2$, we define the particle-hole polarization of an eigenvector $v$ of the Hamiltonian or covariance matrix as
\begin{equation}
    P(v)=-2\,\mathrm{Im}\sum_j v_{2j-1}^* v_{2j}=\langle v|i\Omega|v\rangle .
    \label{eq:polarization}
\end{equation}
For a level, $P(u_a)=|\phi_a|^2-|\chi_a|^2=-\partial_\mu\epsilon_a$, which ranges from $+1$ for a pure particle to $-1$ for a pure hole.

For uniform loss, the Lyapunov equation for the steady state can be written as
\begin{equation}
    [h,\Gamma]=2\gamma_l\big(\Gamma+\Omega\big).
    \label{eq:lyapunov-polarization}
\end{equation}
For $h=0$, Eq.~\eqref{eq:lyapunov-polarization} gives $\Gamma=-\Omega$. Since $\langle \hat{a}_j^\dagger \hat{a}_j\rangle=(1+\Gamma_{2j-1,2j})/2$ and $\Omega_{2j-1,2j}=1$, every site is then empty, so that $-\Omega$ is the covariance matrix of the fermion vacuum, into which the loss alone drives the system. In the eigenbasis of the Hamiltonian, Eq.~\eqref{eq:lyapunov-polarization} gives
\begin{equation}
    \Gamma_{ab}=-\frac{2\gamma_l\,\Omega_{ab}}{2\gamma_l+i(\epsilon_a-\epsilon_b)},
    \label{eq:lorentzian}
\end{equation}
so that the covariance matrix is its vacuum value filtered by a Lorentzian of width $2\gamma_l$. Its diagonal elements are not affected by the filter, $\langle u_a|i\Gamma|u_a\rangle=-P(u_a)$, so that each level keeps the occupancy it has in the fermion vacuum, its hole weight,
\begin{equation}
    \bar{n}_a=\frac{1}{2}\big(1+\langle u_a|i\Gamma|u_a\rangle\big)=|\chi_a|^2=\frac{1}{2}\Big(1+\frac{\partial\epsilon_a}{\partial\mu}\Big).
    \label{eq:occupancy-slope}
\end{equation}
Hence, rising levels are hole-like, and falling levels particle-like, independently of the sign of their energy and of the loss rate. Equation~\eqref{eq:lyapunov-polarization} also fixes the polarization of the eigenvectors of the covariance matrix. Taking its expectation value in an eigenvector, $i\Gamma|v_k\rangle=\lambda_k|v_k\rangle$, the left-hand side vanishes, so that the mode $\hat\alpha_k^\dagger$, which corresponds to $|v_k^*\rangle$, has the polarization $P(v_k^*)=-P(v_k)=\lambda_k=1-2n_k$, implying that a covariance mode loses its polarization only by becoming mixed.

\begin{figure}[H]
    \centering
    \includegraphics[width=0.75\linewidth]{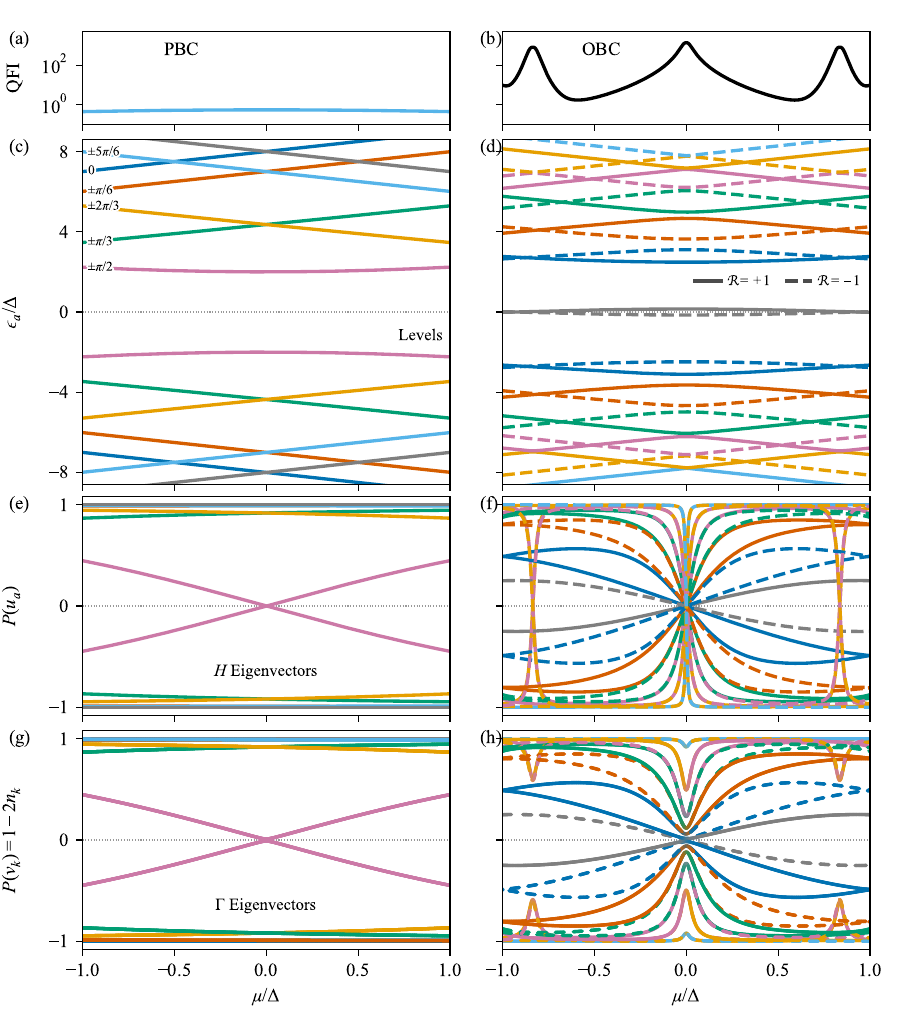}
    \caption{QFI, single-particle levels and particle-hole polarization along $J/\Delta=4$ for an $N=12$ site chain with uniform loss, under PBC (left) and OBC (right). Colors are used to indicate which energy band corresponds to which occupations.  (a) and (b) QFI. (c) and (d) The single-particle energies $\epsilon_a>0$, with eigenvectors $u_a$. The momenta of the PBC levels are indicated, and solid and dashed lines in (d) denote eigenvectors of $\mathcal{R}|u_a\rangle=\pm|u_a\rangle$, respectively. (e) and (f) Polarization $P(u_a)$ of the levels with the same colors as in (c) and (d). (g) and (h) Polarization of the eigenvectors of the covariance matrix.}
    \label{fig:polarization}
\end{figure}

Figure~\ref{fig:polarization} shows the polarization of the energy levels and of the covariance eigenmodes. Away from the crossings, $\Gamma$ is nearly diagonal in the energy eigenbasis, so that the covariance modes coincide with the levels and $\lambda_k\simeq|P(u_a)|$. Under PBC, this holds at every $\mu$, and the polarization of the covariance modes varies smoothly. Under OBC, however, the polarization of two levels at an avoided crossing changes sign within a window of $\mu$ set by the gap, and at $\mu=0$ the additional sub-lattice symmetry leaves every level unpolarized as the chain is split into two decoupled chains for even $N$. On the other hand, the steady state cannot follow this change on scales shorter than the loss rate, so that the covariance modes keep part of their polarization.

For two levels with strong particle-hole mixing, $|\Omega_{ab}|\simeq1$, Eq.~\eqref{eq:lorentzian} gives
\begin{equation}
    \lambda_k\simeq\Big[1+\frac{(\epsilon_a-\epsilon_b)^2}{4\gamma_l^2}\Big]^{-1/2}.
\end{equation}
For the highest-energy pair of modes at $\mu=0$, the energy gap is smaller than the loss rate; thus the covariance modes remain strongly polarized although the individual eigenstates are unpolarized. For larger gaps they become nearly maximally mixed and the rapid rotation of the covariance modes near the avoided crossings produces the QFI peaks.

In summary, the Hamiltonian determines where its eigenvectors switch between particle- and hole-like character, while the loss converts this character into occupations and, through its rate, sets how closely the eigenmodes of the steady state track the energy eigenstates at a given energy gap. For OBC, the levels hybridize into half-particle, half-hole combinations, so fermion loss tends not to fill or empty either level completely. In this case $\Gamma$ passes through a partly mixed state with a coherence between the two levels. On the other hand for PBC, the two levels never mix. One is hole-like and filled, the other particle-like and empty, on both sides of the crossing. $\Gamma$ does not change, so there is no peak. And finally, for the defect, the weak additional perturbation creates small coherence and a little of the filled level leaks into the empty one, while the occupancies stay essentially unchanged.

\section{Ground State versus Steady State}
\begin{figure}[H]
    \centering
    \includegraphics[width=0.7\linewidth]{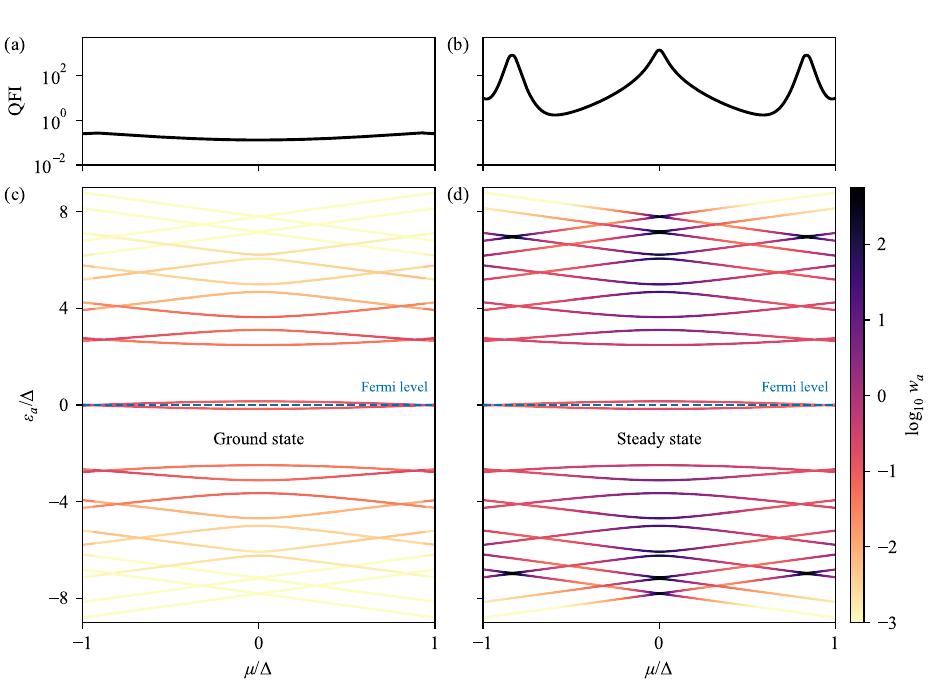}
    \includegraphics[width=0.7\linewidth]{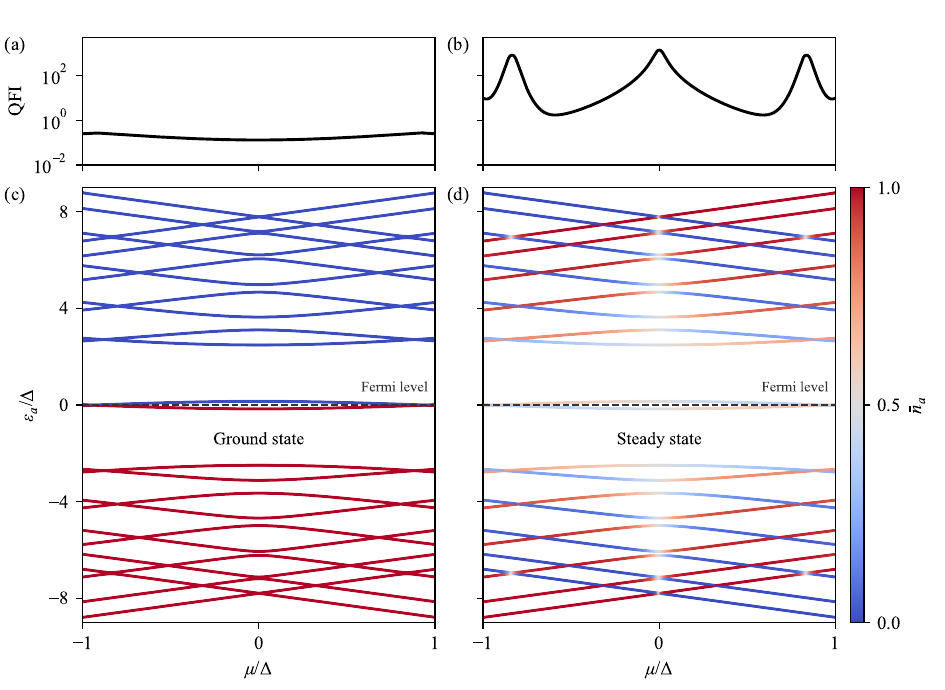}
    \caption{Response and occupancies of the levels along $J/\Delta=4$ for an $N=12$ site chain under OBC, for the ground state and for the steady state with uniform loss. Top: (a) and (b) QFI of the ground state and of the steady state. (c) and (d) The single-particle energies $\epsilon_a$ of both signs, with eigenvectors $u_a$, colored by $w_a$ over all levels $b$, on the same scale for both states. Bottom: (a) and (b) as on the left. (c) and (d) The single-particle energies colored by their occupancy $\bar n_a$. The dashed line marks the Fermi level. In the ground state, the occupancies are set by the sign of the energy, so that only the levels near the Fermi level respond.}
    \label{fig:fermi-level}
\end{figure}

Figure~\ref{fig:fermi-level} contrasts the QFI susceptibility and occupancies of the Hamiltonian ground state and the dissipative steady state. The plots show the full spectrum, including the negative energies and the Fermi level at $\epsilon_a=0$. In the ground state, the occupancies are set by the sign of the energy, $i\Gamma=-\textrm{sign}(ih)$, so that
\begin{equation}
    \langle u_a|\partial_\mu(i\Gamma)|u_b\rangle=\frac{s_a-s_b}{\epsilon_a-\epsilon_b}\,\langle u_a|i\Omega|u_b\rangle,\qquad s_a=\mathrm{sign}(\epsilon_a),
\end{equation}
which couples only levels on opposite sides of the Fermi level. The response of the ground state is therefore largest for the levels closest to the Fermi level and insensitive to the crossings between excited levels. In the steady state, the occupancies follow the particle-hole character of the levels on both sides of the Fermi level, Eq.~\ref{eq:occupancy-slope}, so that the two levels at an avoided crossing exchange a filled and an empty mode even far from the Fermi level, which produces the dominant response. The levels are colored by $w_a=\sum_b|\langle u_a|\partial_\mu\Gamma|u_b\rangle|^2$, summed over all levels $b$ of both signs, which measures how strongly $\Gamma$ changes along the level $a$ and resolves the QFI by level, with $F_Q=\tfrac{1}{2}\sum_{\epsilon_a>0} w_a$ for the pure ground state and a lower bound for the mixed steady state. 

\section{Cross Term Contributions to the Quantum Fisher Information}
\begin{figure}[H]
    \centering
    \includegraphics[width=\linewidth]{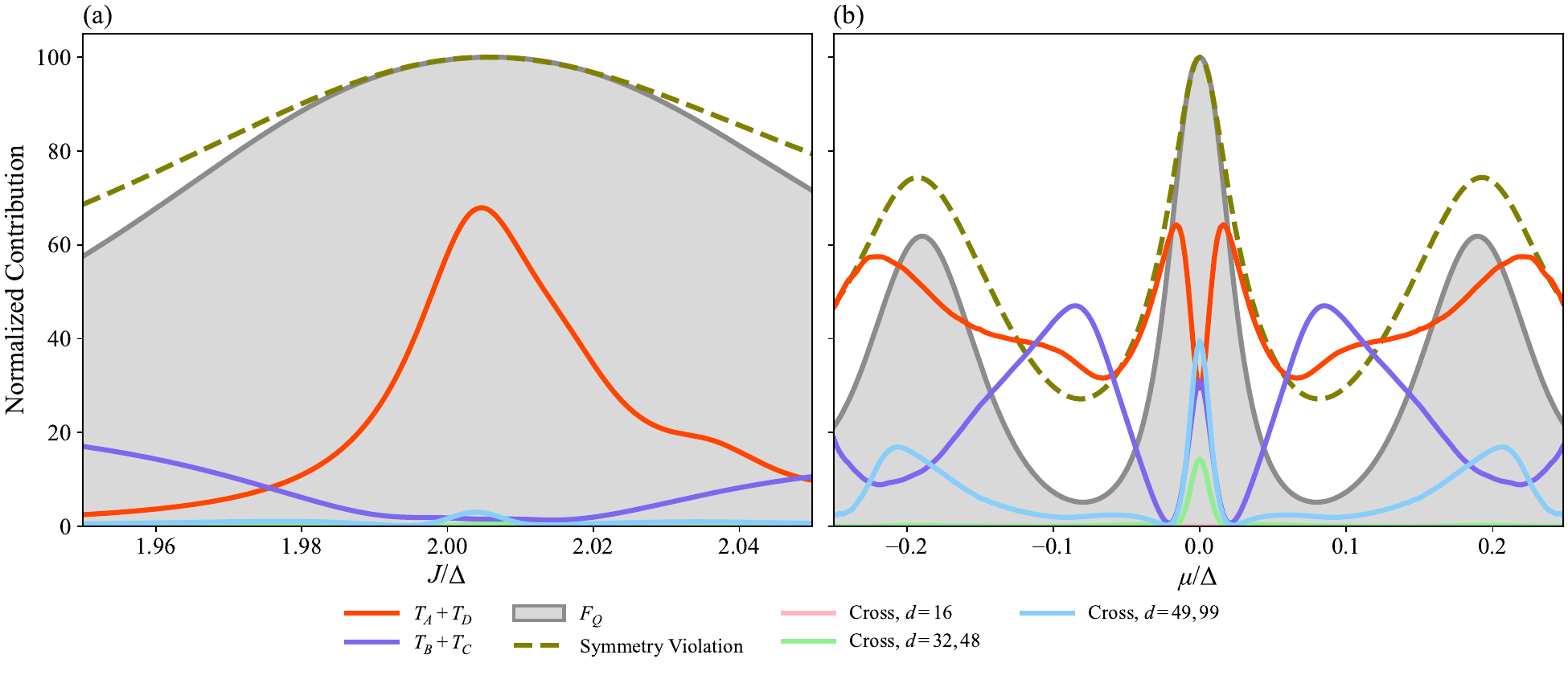}
    \caption{QFI contributions from the rotation channels $A+D$ and $B+C$, obtained from the complete decomposition over all generators, together with their cross term $2d_B(T_A+T_D,\,T_B+T_C)$ for different maximum generator ranges $d$, where $N=100$. (a) DCL regime with PBC at $\mu/\Delta=4$, as a function of $J/\Delta$, with the cross term for $d=16$, $32$, and $49$. (b) Fan lines with OBC at $J/\Delta=4$, as a function of $\mu/\Delta$, with the cross term for $d=16$, $48$, and $99$. Where a cross-term entry in the legend lists two values of $d$, they refer to (a) and (b), respectively. The shaded area shows the total QFI, $F_Q$, and the dashed line shows the deviation from chiral symmetry $||\{\mathcal{S},\Gamma\}||$, both rescaled so that their maxima equal 100.}
    \label{fig:cross-terms}
\end{figure}

In the main text, we have shown only the diagonal contributions of each channel to the QFI.  Figure~\ref{fig:cross-terms} shows the cross term contributions by plotting the normalized contribution of $2d_B(T_A+T_D, T_B+T_C)$, which describes the correlation between the two types of rotation channels for several generator ranges $d$.  We note that this term arises in the case that $G$ in Eq.~\ref{si-eq:lowdin-gram} becomes singular, in other words, responses are linearly dependent. Near the DCL in Fig.~\ref{fig:cross-terms}(a), the cross term stays below 1\% for short generator ranges and reaches only a few percent for the complete set, close to the maxima of the QFI and of the broken symmetry. However, along the fan lines, the cross term is negligible at short range but grows with $d$ at the peaks where the chiral symmetry is most strongly broken, reaching about 40\% of the QFI at $\mu=0$ and about 15\% at the side peaks for the complete set as shown in Fig.~\ref{fig:cross-terms}(b). In terms of the magnitude of the cross terms in these two distinct regimes, we note that two factors make this overlap large along the fan lines. By the Cauchy-Schwarz inequality, $\vert d_B(P, Q)\vert\le\sqrt{d_B(P, P)~ d_B(Q, Q)}$, so a large cross term requires both rotation channels to carry a substantial share of the QFI, which holds along the fan lines but not at the DCL, where $T_B+T_C$ nearly vanishes at the peak.

\section{Spatial Resolution of the Quantum Fisher Information}
\begin{figure}[H]
    \centering
    \includegraphics[width=0.5\linewidth]{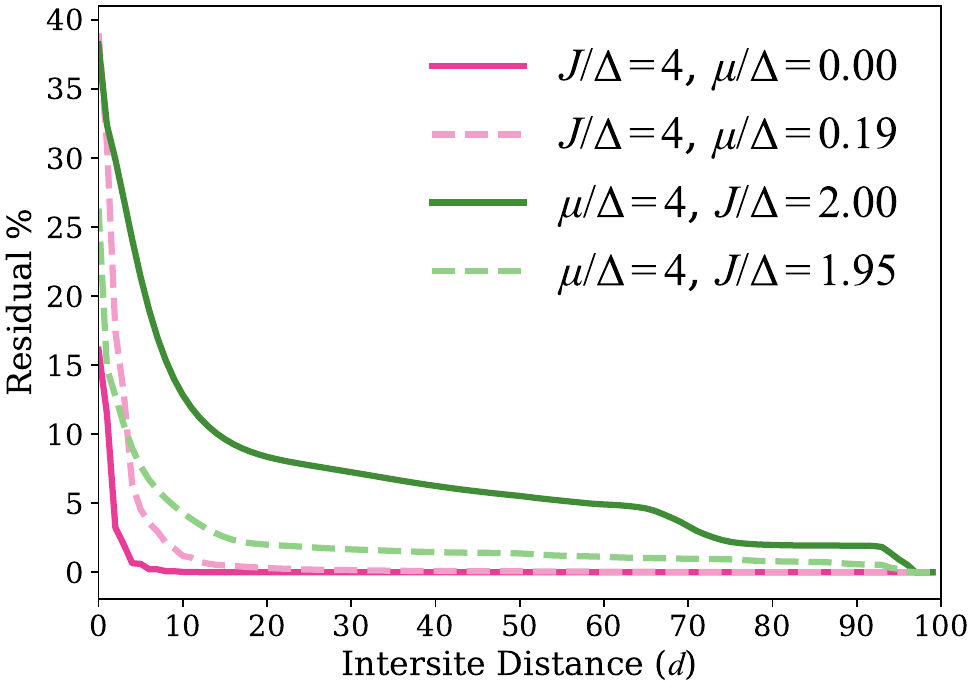}
    \caption{Captured QFI contributions with a set of generators with different $d$ values at three different points including (near) dissipative critical lines (DCL) $|\mu/J| = 2$ and $\mu/J=2.05$, and at or near the $\mu=0.00$ fan line, where $N=100$.}
    \label{fig:range-resolution}
\end{figure}

Another distinction between the DCL and the fan lines is the spatial range of the generators required to capture the steady-state susceptibility. Figure~\ref{fig:range-resolution} shows the residual QFI percentage as the maximum generator range $d$ increases for OBC with $N=100$. Along the fan lines at $J/\Delta=4$, the residual of the central peak at $\mu=0$ decays rapidly, falling below 1\% within a few sites and below 0.1\% around $d\sim10$, and then levels off on a small plateau near $0.001\%$. The side peak at $\mu/\Delta=0.19$ decays more gradually, reaching 1\% around $d\sim10$ and 0.1\% only after a few tens of sites, revealing a rotational response that extends over a larger spatial range. However, near the DCL at $\mu/\Delta=4$, the residual decays relatively slower than the residual along the fan lines. At the critical point $J/\Delta=2$, it remains above 1\% until $d$ approaches the chain length, so the generators must span nearly the entire chain, consistent with expectations from the dissipationless critical exponent of $z=1$. Slightly away from the critical line at $J/\Delta=1.95$, the initial decay is faster and the residual falls to a few percent by $d\sim20$, but a residual of order 1\% persists almost to the end of the chain. These decay profiles reveal the advantage of using the fan lines for quantum sensing, since almost the full response can be picked up over about ten sites, opening the possibility of local detection.  In contrast, near the DCL a measurement that captures the full QFI must detect the response of (nearly) the entire chain.

\section{Quantum Fisher Information Scaling}
\begin{figure}[H]
    \centering
   \includegraphics[width=0.5\columnwidth]{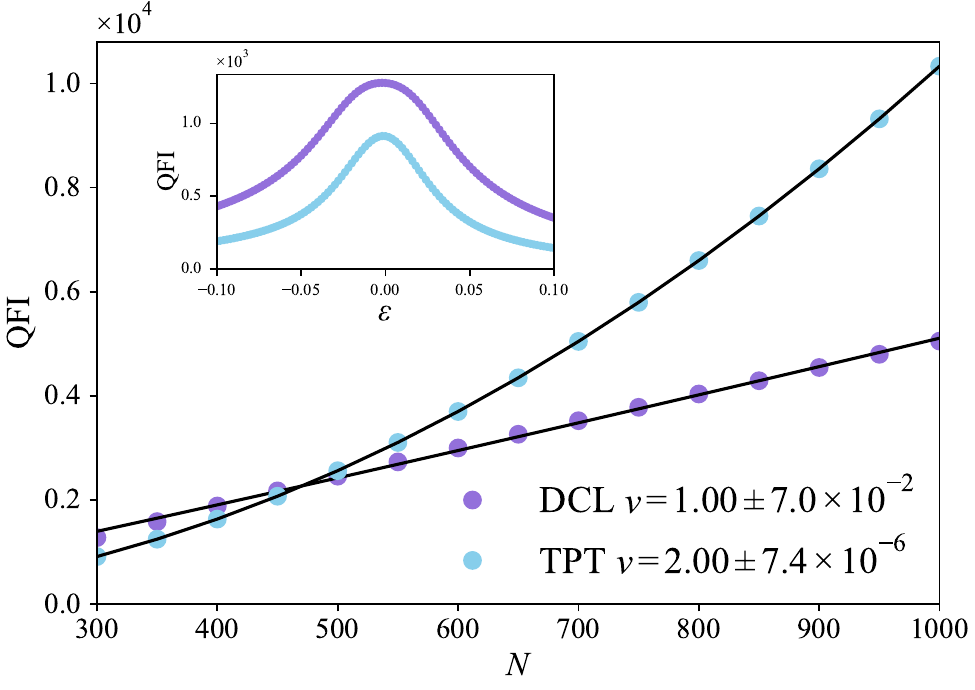} 
    \caption{QFI power law scaling of (near) phase transition points in both equilibrium (TPT), and non-equilibrium settings (DCL) as a function of system size using PBC, where $\mu/J=2$. QFI values near the critical point ($\mu_c= 2J$), where $\varepsilon=\mu-\mu_c=$ and $N=300$ in the inset.}
    \label{fig:tpt-dtpt-scale}
\end{figure}

Finally, we compare the QFI scaling behavior between the equilibrium and non-equilibrium settings in Fig.~\ref{fig:tpt-dtpt-scale}. We find that the steady state response exhibits a linear in system size scaling, whereas the ground state exhibits quadratic scaling, as shown in~\cite{Sarkar:2022, DiFresco:2026}. 
This quadratic scaling is a hallmark of true, asymptotic quantum advantage in sensing protocols; with dissipation we find a QFI response that scales like that of a classical critical point.  

Despite the asymptotic advantage of the ground state, however, we find that at finite system size the QFI of the ground state lies below that of its dissipative  counterpart as shown in Fig.~\ref{fig:tpt-dtpt-scale}. This occurs up to system sizes of approximately $N=450$-$500$ sites. This finite-size advantage is particularly relevant in light of current recent quantum-dot implementations of two- and three-site chains, which remain far from the asymptotic regime~\cite{Dvir:2023, Bordin:2023, Van-Loo:2026, TenHaaf:2024, Zhang:2026}. These two settings also differ in their sensitivity to detuning as shown in the inset of Fig.~\ref{fig:tpt-dtpt-scale}. The equilibrium QFI exhibits sharper sensitivity to detuning $\mu$ from the critical point, whereas non-equilibrium enhancement is more robust over larger detuning, $\varepsilon$. Beyond its robustness against detuning, the steady state retains its parameter sensitivity under the same dissipative dynamics, eliminating the requirement of protecting the sensing resource from the specified loss processes, which would generally be required for ground-state sensing.

\begin{figure}[H]
    \centering
   \includegraphics[width=0.5\columnwidth]{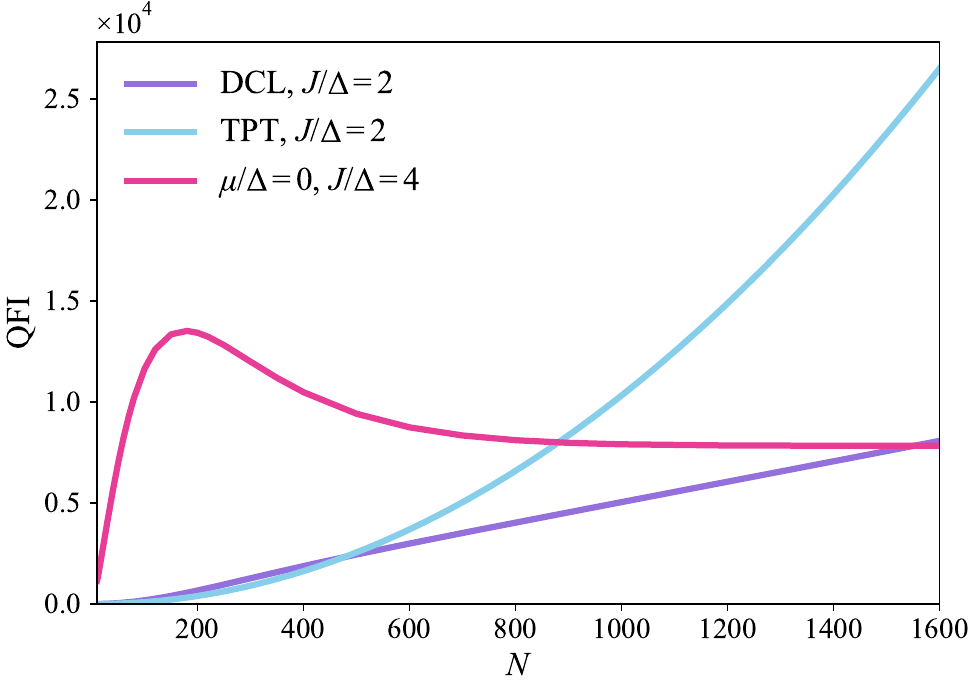} 
    \caption{QFI versus system size at the center of the fan lines, $\mu/\Delta=0$ and $J/\Delta=4$, with OBC, and at $\mu/J=2$ and $J/\Delta=2$ with PBC, both in the steady state at the DCL and in the ground state at the TPT.}
    \label{fig:fan-dcl-scale}
\end{figure}

The QFI response of the fan lines, in contrast, does not increase with system size.  However, it is quantitatively large, and in fact exceeds the response of the DCL throughout the regime where the latter has greater sensitivity than sensing using the pure ground state as shown in Fig.~\ref{fig:fan-dcl-scale}. Thus up to $N \sim 400$, the maximum sensing power of the Kitaev chain is in fact obtained in the dissipative regime, using the response of the fan lines. This advantage extends to longer chains, since the ground-state QFI at the TPT overtakes the response of the fan lines only at $N\sim 900$.

\begin{figure}[H]
    \centering
   \includegraphics[width=\columnwidth]{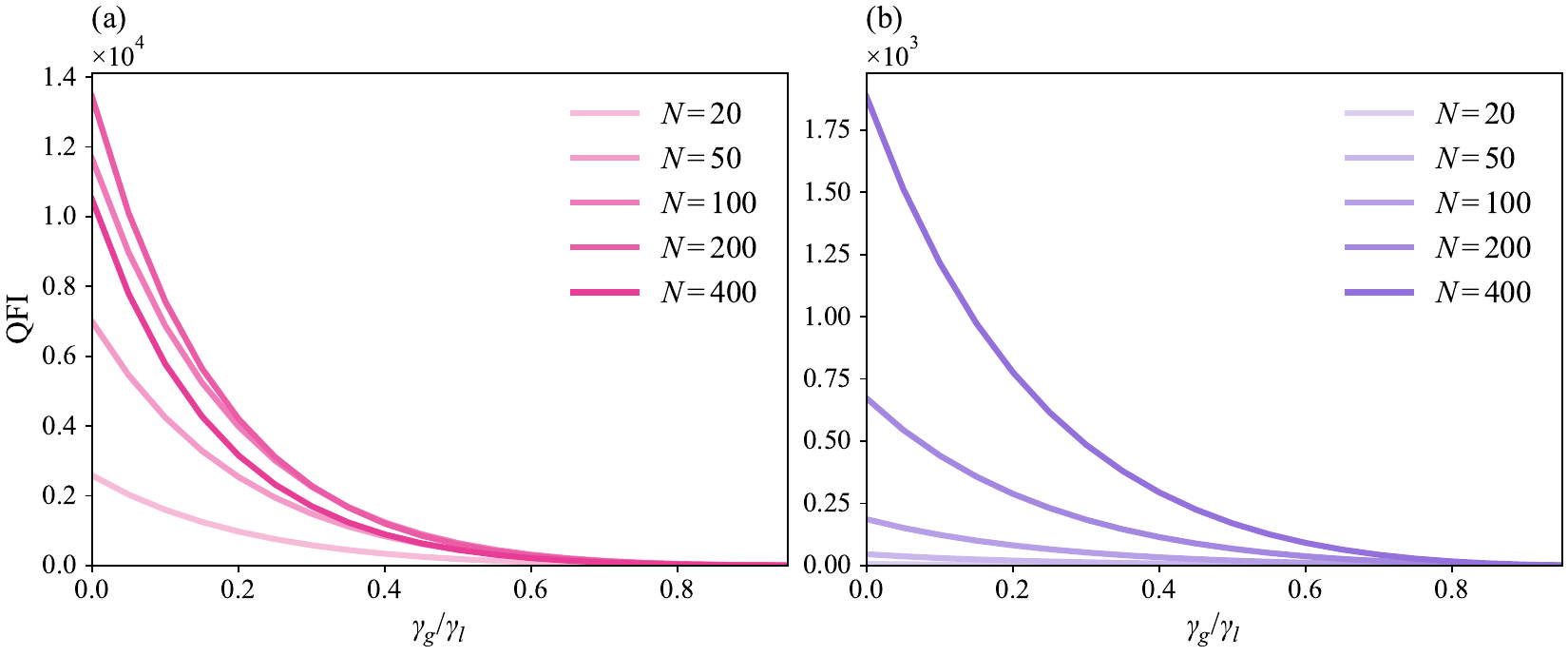} 
    \caption{QFI as a function of the ratio of gain to loss, $\gamma_g/\gamma_l$, with gain and loss on every site and $\gamma_l/\Delta=0.02$, for chains of $N=20$, $50$, $100$, $200$ and $400$ sites, with darker lines for larger $N$. (a) At the center of the fan lines, $\mu=0$ and $J/\Delta=4$, under OBC. (b) At the DCL for $J/\Delta=2$ under PBC.}
    \label{fig:gain-robustness}
\end{figure}

To test the robustness of the QFI against a gain rate, we add the jump operators $\sqrt{\gamma_g}a_j^\dagger$ on every site while keeping $\gamma_l/\Delta=0.02$ fixed. As shown in Fig.~\ref{fig:gain-robustness}, the QFI decreases smoothly with increasing gain, both at the center of the fan and at the DCL. It drops toward zero as $\gamma_g$ approaches $\gamma_l$, where the steady state approaches the infinite-temperature state, $\rho\propto\mathds{1}$, whose covariance matrix vanishes. The relative decrease depends only weakly on the system size and is slightly stronger at the center of the fan.

\clearpage
\section{References}
\bibliography{main}